\pdfoutput=1
\def\twocolumnedition{}
\ifdefined\twocolumnedition
\documentclass[journal]{IEEEtran}
\else
\documentclass[11pt,draftclsnofoot,onecolumn]{IEEEtran}
\fi

\usepackage[T1]{fontenc}
\usepackage[utf8]{inputenc}
\usepackage{amsmath,amssymb,amsthm,mathtools}
\usepackage{array,booktabs,longtable}
\usepackage{graphicx}
\usepackage{xcolor}
\usepackage{tikz}
\usetikzlibrary{arrows.meta,positioning}
\usepackage{microtype}
\usepackage{url}
\usepackage[hidelinks]{hyperref}

\newtheorem{theorem}{Theorem}
\newtheorem{proposition}[theorem]{Proposition}
\newtheorem{lemma}[theorem]{Lemma}

\theoremstyle{definition}

\newcommand{\BSC}{\operatorname{BSC}}
\newcommand{\Ber}{\operatorname{Bernoulli}}
\newcommand{\E}{\mathbb E}
\newcommand{\Prob}{\mathbb P}
\newcommand{\Y}{\mathcal Y}
\newcommand{\cycgeq}{\succeq_{\mathrm{cyc}}}
\newcommand{\cycleq}{\preceq_{\mathrm{cyc}}}
\newcommand{\IMP}{\operatorname{IMP}}
\newcommand{\NAND}{\operatorname{NAND}}
\newcommand{\one}{\mathbf 1}

\title{Non-Reconstruction for Every Common\\
Boolean Gate on the Noisy Two-Dimensional Grid}

\newcommand{\paperauthor}{Rick Fritschek and Rafael F. Schaefer}
\author{Rick~Fritschek and Rafael~F.~Schaefer%
\thanks{R.~Fritschek and R.~F.~Schaefer are with Technische Universit\"at Dresden, Germany (e-mail: \texttt{rick.fritschek@tu-dresden.de}).}}

\hypersetup{
  pdftitle={Non-Reconstruction for Every Common Boolean Gate on the Noisy Two-Dimensional Grid},
  pdfauthor={\paperauthor},
  pdfsubject={Revision v5: all-noise non-reconstruction, dissipation modulo transport, linear integer NAND potential, quadratic-rate exponential decay, and structural rank obstructions},
  pdfkeywords={broadcasting on graphs, noisy computation, probabilistic cellular automata, Boolean gates, path coupling, Lyapunov functions, Bernstein polynomials}
}

\begin{document}

\maketitle

\begin{abstract}
An unbiased bit is broadcast through the directed two-dimensional triangular
grid, where every edge is an independent binary symmetric channel with
crossover probability $\delta\in(0,1/2)$, every interior vertex applies one
common deterministic two-input Boolean rule, and the complete row at depth $k$
is observed. Makur, Mossel, and Polyanskiy conjectured non-reconstruction for
every common rule at every positive noise level and settled AND and XOR.
Bresler, Guo, and Polyanskiy proved non-reconstruction for all common rules at
sufficiently small positive noise, leaving the full interval $0<\delta<1/2$
open because local channel degradation does not automatically induce noise
monotonicity in nonlinear gate networks.

This paper resolves the conjecture across $0<\delta<1/2$ and establishes
explicit quadratic-in-$\delta$ exponential complete-row total-variation decay
for the remaining nonlinear classes (implication and NAND/NOR). Conceptually,
algebraic normal form partitions nonlinear common gates into homogeneous,
spatial, and temporal monotone phases, unifying the proofs via dissipation
modulo local transport. Constructively, we bypass noise monotonicity by proving
contraction directly at every $\delta\in(0,1/2)$. An orientation-sensitive
interface metric with two-bit boundary resets yields rate $1-2\delta^2$ for
implication, while a linear-in-$\delta$ rank-three integer energy paired with
one quadratic coboundary and sequential three-stage boundary coupling yields
rate $1-\delta^2$ for NAND and NOR. Finally, exact cyclic-word obstructions
prove that rank three, linear noise dependence, and $O(\delta^2)$ coercive
drift are sharp within the class of uniformly bounded $u$-only cyclic Lyapunov
potentials.
\end{abstract}


% === BEGIN sections/01_introduction.tex ===
\section{Introduction}
\label{sec:introduction}

Broadcasting on a directed acyclic graph asks whether a single root bit can
still be inferred after passing through many layers of independent noisy
channels and local processing gates. Unlike broadcasting on trees, where
reconstruction is governed by a competition between channel contraction and
exponential boundary growth, directed acyclic graphs fuse noisy descendants at
local gates, enabling potential error correction. This links broadcasting to
noisy circuits, reliable memory, and probabilistic cellular automata
\cite{vonNeumann1956,EvansSchulman1999,MakurMosselPolyanskiy2020}.

Makur, Mossel, and Polyanskiy formulated this problem on the directed
two-dimensional triangular grid \cite{MakurMosselPolyanskiy2022}. Row $k$ has
width $k+1$, each interior vertex applies the same deterministic two-input
Boolean rule to its two noisy parents, and the complete row at depth $k$ is
observed. They conjectured that every positive edge-noise level
$\delta\in(0,1/2)$ destroys root information for every common rule, proving
the conjecture for AND by oriented percolation and for XOR by linearity. For
NAND they introduced a cyclic Lyapunov criterion and found numerical evidence
for local potentials, leaving an analytical proof open.

Bresler, Guo, and Polyanskiy subsequently established the first theorem
covering every common binary gate \cite[Sec.~8]{BreslerGuoPolyanskiy2023}: they
proved that there exists $\epsilon>0$ such that non-reconstruction holds for
every binary rule whenever $0<\delta<\epsilon$, exhibiting explicit
length-three $u$-only cyclic potentials for NAND and implication in their
equations (28) and (29). As they emphasized, however, no monotonicity of
reconstruction in $\delta$ was known, leaving the intermediate regime and the
full interval $0<\delta<1/2$ unresolved.

\subsection{Why noise monotonicity is not immediate}

Intuitively, increasing the crossover probability $\delta$ on every edge should
make root reconstruction harder. In a network of nonlinear gates, however,
local degradation of individual binary symmetric channels does not
automatically induce a global degradation ordering of the complete-row channels
$P_{X_k\mid S}$. Raising $\delta$ simultaneously alters the joint input
distribution seen by downstream gates, changing which gates are forced to a
constant output by one input and which remain sensitive to an upstream
disagreement. Standard data-processing or coupling comparisons between two
networks operating at different noise levels $\delta_1<\delta_2$ therefore do
not close directly: a gate that cancels disagreements at $\delta_1$ can be
shifted into a sensitive regime at $\delta_2$.

The results below bypass cross-noise comparison altogether. Rather than trying
to deduce larger-noise non-reconstruction from a small-noise theorem, both new
proofs establish strict one-step contraction directly for every
$\delta\in(0,1/2)$ (via a parameter-dependent path metric for implication and
via the global cyclic inequality
$\mathcal C_\delta W_\delta\cycleq(1-\delta^2)W_\delta$ for NAND) without
comparing systems at distinct noise levels.

\subsection{Phase geometry and dissipation modulo transport}

A second conceptual ingredient organizes all sixteen two-input rules before any
Lyapunov functional is constructed. Every binary Boolean function has a unique
algebraic normal form over $\mathbb F_2$:
\[
f(x,y)=a\oplus bx\oplus cy\oplus dxy.
\]
When $d=0$, the rule is affine (constant, essentially unary, or parity-like).
When $d=1$, it factors uniquely as
\[
f(x,y)=(a\oplus bc)\oplus
\bigl((x\oplus c)\wedge(y\oplus b)\bigr),
\]
meaning it is AND up to input and output complements. Equivalently, every
nonlinear two-input gate is \emph{canalizing}: setting either input to its
forcing value ($x=c$ or $y=b$) fixes the output to the background value
$a\oplus bc$ regardless of the other input (for example, $0$ forces
$\mathrm{AND}(0,y)=0$ and $\NAND(0,y)=1$). Requiring those
complements to be compatible across the grid partitions nonlinear common gates
into three monotone phase geometries:
\begin{itemize}
\item a \emph{homogeneous} monotone medium (AND/OR),
\item a \emph{spatially alternating} medium with OR and AND alternating across columns
(the four asymmetric implication rules), and
\item a \emph{temporally alternating} medium with OR and AND alternating across rows
(NAND/NOR).
\end{itemize}

Across all three nonlinear phases, canalization dissipates interior uncertainty
only after possible local transport along an interface or between
overlapping local words. Schematically, each one-step update decomposes as
\[
\text{local change} = \text{transport} - \text{dissipation}.
\]
Because local counts can grow temporarily when uncertainty moves, a valid
contraction functional must measure unresolved information modulo this local
transport. In the homogeneous phase, oriented percolation already captures
disagreement transport \cite{MakurMosselPolyanskiy2022}. In the spatial phase,
the spatial XOR gauge directly yields an order-preserving AND/OR interior in which
disagreements carry a persistent left--right orientation: a forward interface
can split into two descendants, whereas a reverse interface is killed
noiselessly and propagates only on a noise event. Assigning different costs to
these orientations produces a one-step path metric that contracts at rate
$1-2\delta^2$ across all of $(0,1/2)$ once paired with a canalizing $4\delta^2$
two-bit boundary reset.

In the temporal phase (NAND/NOR), the monotone rule flips globally on every
row, so no fixed one-row interface orientation persists. The geometric
classification explains why a spatial path metric does not transfer directly.
Working instead in time-homogeneous native NAND coordinates on the ternary
coupled alphabet $\{0,1,u\}$, transport occurs between overlapping words and is
isolated by a coboundary difference $h_\delta(abc)-h_\delta(bcd)$. This
difference telescopes to zero around every cyclic word, reassigning local
energy without changing the global total.
Here an explicit left--right symmetric, linear-in-$\delta$ rank-three integer
energy
\begin{align*}
W_\delta
&=2\{u\}
 +(1-2\delta)\bigl(\{1u\}+\{u1\}+\{01u\}+\{u10\}\bigr)\\
&\quad+2\delta\bigl(\{0u0\}+\{10u\}+\{u01\}+2\{11u\}+2\{u11\}\bigr)
\end{align*}
with integer weights in $\{0,1,2,3\}$ satisfies $2\{u\}\cycleq W_\delta\cycleq 6\{u\}$ directly and,
paired with a single quadratic anti-symmetric coboundary $h_\delta$, certifies
$\mathcal C_\delta W_\delta\cycleq(1-\delta^2)W_\delta$ across all of
$[0,1/2]$. Combined with three-site boundary admissibility and a sequential
three-stage boundary coupling (whose $O(k^2(1-2\delta)^k)$ tail strictly outpaces
$(1-\delta^2)^k$ on all of $(0,1/2)$), this yields explicit exponential decay
$\Delta_k\leq C_\delta^{\mathrm N}(1-\delta^2)^k$ for all $k\geq0$.

Local word-counting Lyapunov functions also appear in the analysis of
one-dimensional probabilistic cellular automata, notably in the weight-function
ergodicity proofs of Holroyd, Marcovici, and Martin for percolation-game PCAs
\cite{HolroydMarcoviciMartin2019}, alongside the classical positive-rate
constructions of G{\'a}cs and Gray \cite{Gacs2001,Gray2001}. In the present
cyclic formulation, the single quadratic coboundary $h_\delta$ isolates the
local transport terms in \eqref{eq:G-abcd} and leaves $35$ explicit
nonnegative integer polynomial identities.

\subsection{Three levels of contribution and scope}

The paper contributes at three distinct levels:
\begin{enumerate}
\item \emph{Conceptual (geometry of uncertainty and transport):} Algebraic
normal form partitions nonlinear common gates into homogeneous, spatial, and
temporal monotone phases, explaining why different contraction mechanisms are
needed and unifying the nonhomogeneous proofs under dissipation modulo local
transport.

\item \emph{Constructive (all-noise exponential decay bypassing noise
monotonicity):} Both nonhomogeneous classes are proved to contract directly
throughout $0<\delta<1/2$, with explicit quadratic-in-$\delta$ complete-row
total-variation bounds $\Delta_k\leq C_\delta^{\mathrm I}(1-2\delta^2)^k$ for
implication (via an orientation-sensitive path metric and canalizing boundary
reset) and $\Delta_k\leq C_\delta^{\mathrm N}(1-\delta^2)^k$ for NAND/NOR (via the linear
integer rank-three energy $W_\delta$, one quadratic coboundary $h_\delta$ with
$35$ nonnegative integer Bernstein rows, and sequential three-stage boundary
coupling).
Together with the elementary affine cases and the AND/XOR theorems of
\cite{MakurMosselPolyanskiy2022}, this completes the common-gate conjecture on
all of $(0,1/2)$.

\item \emph{Structural (limitations of local $u$-only Lyapunov potentials):}
Within the class of $u$-only cyclic potentials of
\cite[Theorem~3]{MakurMosselPolyanskiy2022} (for any positive domination
constant $C(\delta)>0$), exact cyclic-word identities show why each feature of
$W_\delta$ is forced at low noise. Rank one succeeds if and only if
$\delta\in[\frac{3-\sqrt{5}}{4},1/2)$. Rank two fails throughout $(0,1/9]$ yet
succeeds at $\delta=1/8$, bracketing the transition inside $(1/9,1/8]$. No
noise-independent (degree-zero) rank-three potential exists on any
$(0,\epsilon)$, making linear dependence on $\delta$ minimal. Finally, no
uniformly bounded rank-three family achieves coercive drift faster than
$O(\delta^2)$ as $\delta\downarrow0$, so proving linear-in-$\delta$ decay for
NAND would require going beyond uniformly bounded rank-three $u$-only
potentials.
\end{enumerate}

The AND and XOR theorems of Makur--Mossel--Polyanskiy are used for those two
classes in Theorem~\ref{thm:main}, while the implication and NAND/NOR proofs
are self-contained. All results concern one common interior gate, while
allowing different gates across interior vertices remains open.

\subsection{Organization}

Section~\ref{sec:model-results} defines the model and states the main theorems.
Section~\ref{sec:reductions} develops the algebraic classification and phase
geometry. Section~\ref{sec:implication} treats the spatial phase (implication),
and Section~\ref{sec:nand} treats the temporal phase (NAND/NOR), beginning with
the hierarchy of lower-rank obstructions that motivate $W_\delta$ and including
a subsection explaining how $W_\delta$ and $h_\delta$ were constructed. Section~\ref{sec:completion} assembles the main theorem, synthesizes
dissipation modulo transport, and discusses open problems. The appendices contain the exact implication margins,
the $35$-row integer NAND certificate, and the exact sharpness proofs.
% === END sections/01_introduction.tex ===
% === BEGIN sections/02_model_results.tex ===
\section{Model and Main Results}
\label{sec:model-results}

Let
\[
G=\{(k,j):k\geq0,\ 0\leq j\leq k\}
\]
be the directed triangular grid with edges
\[
(k,j)\longrightarrow(k+1,j),
\qquad
(k,j)\longrightarrow(k+1,j+1).
\]
The source is an unbiased bit
\[
S=X_{0,0}\sim\Ber(1/2).
\]
Every directed edge carries an independent $\BSC(\delta)$ with fixed
$0<\delta<1/2$: an edge with input $x$ outputs $x\oplus N$, where
$N\sim\Ber(\delta)$, and all edge-noise variables across all vertices and rows
are mutually independent.

Fix one deterministic Boolean rule
\[
f:\{0,1\}^2\longrightarrow\{0,1\}.
\]
Every interior vertex applies $f$ to its two noisy parent bits, while
following \cite{MakurMosselPolyanskiy2022} the two one-parent boundary
vertices apply the identity rule to their noisy input. Thus for every
$k\geq1$,
\begin{align}
X_{k,0}
&=X_{k-1,0}\oplus N_{k,0},
\label{eq:left-boundary-update}\\
X_{k,j}
&=f\bigl(
X_{k-1,j-1}\oplus N_{k,j}^{\mathrm L},\,
X_{k-1,j}\oplus N_{k,j}^{\mathrm R}
\bigr),
\label{eq:grid-update}\\
X_{k,k}
&=X_{k-1,k-1}\oplus N_{k,k},
\label{eq:right-boundary-update}
\end{align}
with \eqref{eq:grid-update} applied for every $1\leq j\leq k-1$.

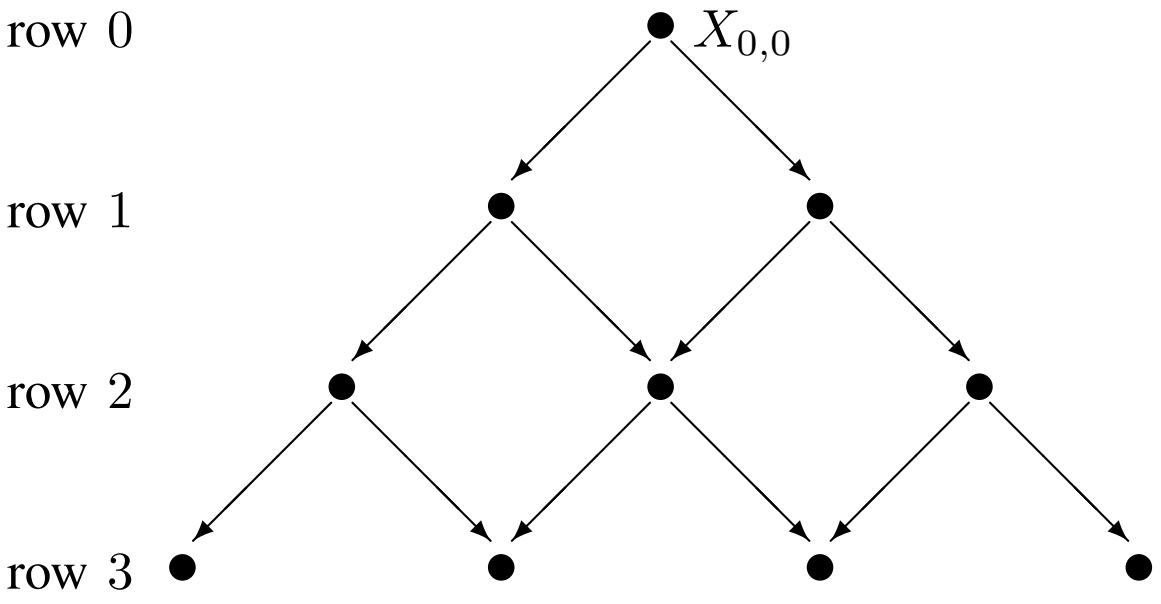
\begin{figure}[t]
\centering
\setlength{\unitlength}{1pt}
\begin{picture}(250,130)
\put(125,116){\circle*{5}}
\put(131,112){$X_{0,0}$}
\put(95,82){\circle*{5}}
\put(155,82){\circle*{5}}
\put(65,48){\circle*{5}}
\put(125,48){\circle*{5}}
\put(185,48){\circle*{5}}
\put(35,14){\circle*{5}}
\put(95,14){\circle*{5}}
\put(155,14){\circle*{5}}
\put(215,14){\circle*{5}}
\put(123,113){\vector(-1,-1){26}}
\put(127,113){\vector(1,-1){26}}
\put(93,79){\vector(-1,-1){26}}
\put(97,79){\vector(1,-1){26}}
\put(153,79){\vector(-1,-1){26}}
\put(157,79){\vector(1,-1){26}}
\put(63,45){\vector(-1,-1){26}}
\put(67,45){\vector(1,-1){26}}
\put(123,45){\vector(-1,-1){26}}
\put(127,45){\vector(1,-1){26}}
\put(183,45){\vector(-1,-1){26}}
\put(187,45){\vector(1,-1){26}}
\put(2,112){row $0$}
\put(2,78){row $1$}
\put(2,44){row $2$}
\put(2,10){row $3$}
\end{picture}
\caption{The directed triangular grid. Every directed edge is an independent
$\BSC(\delta)$, every interior vertex uses one common two-input Boolean rule,
and the two one-parent boundary vertices apply the identity rule.}
\label{fig:grid}
\end{figure}

Write
\[
X_k=(X_{k,0},\ldots,X_{k,k}),
\qquad
P_{k,s}:=P_{X_k\mid S=s},\quad s\in\{0,1\},
\]
where $P_{X_k\mid S}$ is the binary-input channel from the source to the
complete row. In particular, for $x\in\{0,1\}^{k+1}$,
\[
P_{k,s}(x)=\Prob(X_k=x\mid S=s).
\]
The row coordinates need not be independent. The process forms the Markov
chain $S\to X_k\to X_{k+1}$ with a depth-dependent row channel
$P_{X_{k+1}\mid X_k}$.

For distributions $P,Q$ on a finite alphabet, use the normalization
\[
\lVert P-Q\rVert_{\mathrm{TV}}
:=\frac12\sum_x|P(x)-Q(x)|.
\]
The complete-row distinguishing advantage is
\[
\Delta_k:=\lVert P_{k,1}-P_{k,0}\rVert_{\mathrm{TV}}.
\]
For the unbiased binary source, the optimal (MAP) reconstruction error is
\begin{equation}
p_{\mathrm e}^{\star}(k)
=\frac12(1-\Delta_k).
\label{eq:bayes-error-tv}
\end{equation}

\begin{theorem}[Common-gate non-reconstruction]
\label{thm:main}
For every $\delta\in(0,1/2)$ and every deterministic Boolean rule
$f:\{0,1\}^2\to\{0,1\}$ used at every interior vertex,
\[
\lim_{k\to\infty}\Delta_k=0.
\]
Consequently, $p_{\mathrm e}^{\star}(k)\to1/2$.
\end{theorem}

The implication and NAND/NOR classes, previously known qualitatively for
sufficiently small noise \cite[Sec.~8]{BreslerGuoPolyanskiy2023}, obey a
stronger quantitative statement with explicit quadratic-in-$\delta$ decay rates
throughout the full interval.

\begin{theorem}[Exponential decay for the nonhomogeneous phases]
\label{thm:new-exponential}
Fix $\delta\in(0,1/2)$. If $f$ belongs to the asymmetric implication orbit
or the NAND/NOR orbit, then there are explicit constants
$C_{f,\delta}<\infty$ and $c_{f,\delta}>0$ with
$c_{f,\delta}=\Omega(\delta^2)$ uniformly on $(0,1/2)$ such that
\[
\Delta_k
\leq C_{f,\delta}e^{-c_{f,\delta}k}
\qquad\text{for all }k\geq0.
\]
Specifically, for NAND and NOR one may take
$e^{-c_{f,\delta}}=1-\delta^2$, and for the implication orbit one may take
$e^{-c_{f,\delta}}=1-2\delta^2$ (more generally $q_{\delta,M}^{\mathrm I}$
from \eqref{eq:global-q-imp} for any $M>1/\delta^2$).
\end{theorem}

These statements also have an operational mutual-information interpretation.
For an unbiased binary source and information measured in bits,
\begin{equation}
1-h_2\!\left(\frac{1-\Delta_k}{2}\right)
\leq I(S;X_k)
\leq \Delta_k,
\label{eq:tv-to-information}
\end{equation}
where $h_2$ is the binary entropy function in bits. Indeed, put
$\eta_k(x)=P_{S\mid X_k}(1\mid x)$ on the support of $P_{X_k}$. Bayes' rule
gives $\Delta_k=\E|2\eta_k(X_k)-1|$, while
$I(S;X_k)=\E[1-h_2(\eta_k(X_k))]$. Because $p\mapsto 1-h_2(p)$ is convex on
$[0,1]$ and symmetric about $1/2$ with values $1$ at $p\in\{0,1\}$ and $0$ at
$p=1/2$, the chord bound gives $1-h_2(p)\leq|2p-1|$ for all $p\in[0,1]$, while
Jensen's inequality yields the lower bound. Thus $I(S;X_k)\to0$ is equivalent
to $\Delta_k\to0$ for every common rule, and the exponential upper bounds of
Theorem~\ref{thm:new-exponential} transfer directly to $I(S;X_k)$ with no
dimension-dependent loss.

The NAND construction also satisfies a sharp structural characterization in
rank, polynomial degree, and coercive-drift scaling within the class of
$u$-only cyclic potentials defined in Section~\ref{sec:nand}. Because rescaling
any feasible potential by $1/C(\delta)$ normalizes the domination constant in
\cite[Theorem~3]{MakurMosselPolyanskiy2022} to one without changing rank,
the following statement applies to all positive domination constants
$C(\delta)>0$.

\begin{theorem}[Structural sharpness and rank obstructions for $u$-only NAND potentials]
\label{thm:rank-minimality}
Within the class of $u$-only cyclic potentials for
\cite[Theorem~3]{MakurMosselPolyanskiy2022} with any $C(\delta)>0$:
\begin{enumerate}
\item A rank-one potential exists if and only if
$\delta\in\bigl[\frac{3-\sqrt{5}}{4},\frac12\bigr)$.
\item No rank-two potential exists for any $\delta\in(0,1/9]$. By contrast, a
rank-two potential exists at $\delta=1/8$ (bracketing the onset of rank-two
feasibility within $(1/9,1/8]$, without determining the exact threshold).
\item No noise-independent (degree-zero) rank-three potential exists on any
open interval $(0,\epsilon)$. By contrast, the explicit linear (degree-one)
integer family $W_\delta$ in \eqref{eq:nand-potential} is feasible across all
$[0,1/2]$.
\item No uniformly bounded family of rank-three $u$-only potentials with
$w_\delta\cycgeq\{u\}$ achieves coercive drift
$w_\delta-\mathcal C_\delta w_\delta\cycgeq c(\delta)\{u\}$ with
$c(\delta)/\delta^2\to\infty$ as $\delta\downarrow0$. By contrast, $W_\delta$
achieves direct multiplicative contraction $(1-\delta^2)$ uniformly across
$[0,1/2]$.
\end{enumerate}
In particular, within this class of $u$-only cyclic potentials, rank three is
minimal on $(0,1/9]$ and for any all-noise family, degree one is the minimal
polynomial degree in $\delta$ at rank three, and $\Theta(\delta^2)$ is the
sharp coercive-drift scaling for uniformly bounded rank-three families. Part~(4)
is a limitation of the uniformly bounded rank-three proof method, not a lower
bound on the true information-dissipation rate of $\Delta_k$.
\end{theorem}

The proof of Theorem~\ref{thm:main} follows the gate classification in
Section~\ref{sec:reductions}. Elementary coupling settles constant and unary
rules (also with exponential decay), and the published XOR and AND theorems
settle the affine two-input and homogeneous nonlinear classes.
Sections~\ref{sec:implication} and~\ref{sec:nand} prove the two remaining
phase cases and Theorem~\ref{thm:rank-minimality}.
% === END sections/02_model_results.tex ===
% === BEGIN sections/03_reductions.tex ===
\section{Boolean Algebra, Gauges, and Phase Geometry}
\label{sec:reductions}

The common-gate problem has a natural algebraic classification. Affine gates
propagate information by linear or one-dimensional mechanisms. Nonlinear
gates are canalizing and become monotone AND/OR media after a compatible
change of coordinates. The geometry of that coordinate change determines the
proof mechanism.

\subsection{Coordinatewise XOR gauges}

Let $m=(m_{k,j})_{k\geq0,\,0\leq j\leq k}$ be a deterministic binary mask and
define the gauged row variables
\begin{equation}
Z_{k,j}=X_{k,j}\oplus m_{k,j}.
\label{eq:gauge-definition}
\end{equation}
At an interior vertex $(k,j)$, substituting $X=Z\oplus m$ into
\eqref{eq:grid-update} and commuting the deterministic mask bits past the edge
noises gives
\[
(Z_{k-1,j}\oplus m_{k-1,j})\oplus N_{k,j}^{\mathrm R}
=(Z_{k-1,j}\oplus N_{k,j}^{\mathrm R})\oplus m_{k-1,j},
\]
and analogously for the left parent. Hence
\[
Z_{k,j}
=\tilde{f}_{k,j}\bigl(
Z_{k-1,j-1}\oplus N_{k,j}^{\mathrm L},\,
Z_{k-1,j}\oplus N_{k,j}^{\mathrm R}
\bigr),
\]
where the transformed local rule associated with the mask triple
$(m_{k-1,j-1},m_{k-1,j},m_{k,j})$ is
\begin{equation}
\tilde{f}_{k,j}(z_1,z_2)
=f(z_1\oplus m_{k-1,j-1},\, z_2\oplus m_{k-1,j})\oplus m_{k,j}.
\label{eq:gauged-rule}
\end{equation}
Because the exact same noise variables $N_{k,j}^{\mathrm L}$ and
$N_{k,j}^{\mathrm R}$ remain in place unchanged, the gauged process still
evolves over independent $\BSC(\delta)$ edges.

Write $Z_k=(Z_{k,0},\ldots,Z_{k,k})$, $m_k=(m_{k,0},\ldots,m_{k,k})$, and
$\mu_{k,s}:=P_{Z_k\mid S=s}$. For each depth $k$, the map
$x\mapsto x\oplus m_k$ is a deterministic bijection on $\{0,1\}^{k+1}$.
Therefore
\begin{equation}
\lVert\mu_{k,1}-\mu_{k,0}\rVert_{\mathrm{TV}}=\Delta_k.
\label{eq:gauge-tv}
\end{equation}
Mutual information and optimal reconstruction error are likewise invariant.
At the one-parent boundaries \eqref{eq:left-boundary-update} and
\eqref{eq:right-boundary-update}, the same substitution gives
$Z_{k,0}=(Z_{k-1,0}\oplus N_{k,0})\oplus(m_{k-1,0}\oplus m_{k,0})$ (and
analogously for $Z_{k,k}$), which is noisy identity when the parent and child
mask bits agree and noisy NOT when they differ.

The constant mask $m_{k,j}\equiv1$ induces the global complement
\begin{equation}
\tilde{f}(z_1,z_2)=f(z_1\oplus 1,\, z_2\oplus 1)\oplus 1,
\label{eq:global-complement}
\end{equation}
leaves both boundaries as noisy identity, and flips the root bit to
$Z_{0,0}=1\oplus S$. Swapping the source labels $s\in\{0,1\}$ exchanges the
two conditional row distributions and preserves $\Delta_k$ by symmetry of total
variation. Reflection $j\mapsto k-j$ exchanges the two inputs of $f$, fixes
$Z_{0,0}=S$, and maps both noisy-identity boundaries to each other. Both
operations therefore preserve the common-gate geometry and every row
distinguishing advantage $\Delta_k$.

\subsection{Affine gates and one-corner gates}

Every Boolean function of two variables has a unique algebraic normal form
over $\mathbb F_2$ (with multiplication given by logical AND):
\begin{equation}
f(x,y)=a\oplus bx\oplus cy\oplus dxy,
\qquad a,b,c,d\in\{0,1\}.
\label{eq:boolean-anf}
\end{equation}
The nonlinear coefficient is
\begin{equation}
d=f(0,0)\oplus f(0,1)\oplus f(1,0)\oplus f(1,1).
\label{eq:nonlinearity-parity}
\end{equation}
Complementing or exchanging the inputs only permutes the four terms in
\eqref{eq:nonlinearity-parity}, and complementing the output flips all four
terms without changing their sum modulo $2$. Hence $d$ is invariant under
every XOR gauge and input reflection, so no change of coordinates can mix
affine gates ($d=0$) with nonlinear gates ($d=1$).

\begin{proposition}[Structural classification of binary gates]
\label{prop:boolean-structure}
Under global complementation and input reflection, the sixteen common
two-input rules partition into the seven classes in
Table~\ref{tab:boolean-orbits}. The affine classes are constants,
projections, complemented projections, and parity. Every nonlinear gate ($d=1$) in \eqref{eq:boolean-anf} factors uniquely as
\begin{equation}
f(x,y)=(a\oplus bc)\oplus
\bigl((x\oplus c)\wedge(y\oplus b)\bigr),
\label{eq:one-corner-form}
\end{equation}
and the nonlinear classes are the homogeneous AND/OR pair, the temporal
NAND/NOR pair, and the four asymmetric implication rules.
\end{proposition}

\begin{table}[t]
\centering
\caption{Algebraic classes and their propagation mechanisms.}
\label{tab:boolean-orbits}
\begin{tabular}{llll}
\toprule
Type & Representative & Size & Mechanism\\
\midrule
Affine & $0$ & $2$ & boundary only\\
Affine & $x$ & $2$ & one selected path\\
Affine & $\neg x$ & $2$ & one selected path\\
Affine & $x\oplus y$ & $2$ & linear/coding\\
Nonlinear & $x\wedge y$ & $2$ & homogeneous phase\\
Nonlinear & $\NAND(x,y)$ & $2$ & temporal phase\\
Nonlinear & $x\Rightarrow y$ & $4$ & spatial phase\\
\bottomrule
\end{tabular}
\end{table}

\begin{proof}
If $d=0$ in \eqref{eq:boolean-anf}, then $(b,c)$ has Hamming weight zero,
one, or two. These alternatives give constants, essentially unary rules, and
XOR/XNOR, respectively. Reflection exchanges the two choices of the
essential unary input. Under \eqref{eq:global-complement}, a projection is
fixed and a complemented projection is fixed, while constants and parity gates
are paired with their complements. This gives the first four rows and their
sizes ($2+2+2+2=8$).

Suppose $d=1$. Expanding $(x\oplus c)\wedge(y\oplus b) = bc\oplus bx\oplus cy\oplus xy$
over $\mathbb F_2$ yields \eqref{eq:one-corner-form} directly from
\eqref{eq:boolean-anf}. Thus $f$ takes the background value $a\oplus bc$ at
three inputs and the opposite value only at the corner $(1\oplus c,1\oplus b)$.
Reflection exchanges $b$ and $c$ while fixing $a\oplus bc$, and global
complementation \eqref{eq:global-complement} flips all three bits
$(a\oplus bc,c,b)\mapsto(1\oplus a\oplus bc,1\oplus c,1\oplus b)$. The eight
nonlinear gates therefore split into the three orbits
$b=c=a\oplus bc$ (AND/OR, size $2$), $b=c\neq a\oplus bc$ (NAND/NOR, size $2$),
and $b\neq c$ (asymmetric implication, size $4$).
\end{proof}

The classification also identifies canalization as the common nonlinear
mechanism: three input corners map to one background value, and only one
corner sustains the opposite value. The three nonlinear classes differ only in
how the required input and output complements fit together across the grid.

\subsection{The three monotone phase geometries}

\begin{proposition}[Phase normal forms]
\label{prop:phase-normal-forms}
Up to global complementation and reflection, every nonlinear common gate is
gauge-equivalent at interior vertices to one of the following AND/OR media:
\begin{enumerate}
\item a homogeneous medium, for common AND or OR,
\item a spatially alternating medium, with OR at even interior sites and AND at odd
interior sites, for common implication (with noisy-identity left boundary and
noisy-NOT right boundary), and
\item a temporally alternating medium, with OR on even rows and AND on odd rows,
for common NAND (with noisy-NOT boundaries on both sides).
\end{enumerate}
\end{proposition}

\begin{proof}
The zero mask gives the homogeneous statement. For implication
$f(x,y)=(x\Rightarrow y)=\neg x\vee y$, use the spatial mask
\begin{equation}
m_{k,j}^{\mathrm I}=j\bmod2,
\label{eq:imp-mask}
\end{equation}
which fixes $Z_{0,0}=S$. At odd interior $j$, the mask triple in
\eqref{eq:gauged-rule} is $(0,1,1)$ and
\[
(x\Rightarrow\neg y)\oplus1=x\wedge y.
\]
At even interior $j$, the mask triple is $(1,0,0)$ and
\[
(\neg x\Rightarrow y)=x\vee y.
\]
The left boundary $(k,0)$ has parent and child masks $(0,0)$, giving noisy
identity, whereas the right boundary $(k,k)$ has parent mask $(k-1)\bmod2$
and child mask $k\bmod2$, giving noisy NOT.

For NAND, use the temporal mask
\begin{equation}
m_{k,j}^{\mathrm N}=k\bmod2,
\label{eq:nand-mask}
\end{equation}
which also fixes $Z_{0,0}=S$. On an odd output row the mask triple is
$(0,0,1)$, so $\NAND(x,y)\oplus1=x\wedge y$. On an even output row the mask
triple is $(1,1,0)$, so $\NAND(\neg x,\neg y)=x\vee y$. Both boundaries
change mask bit at every row and become noisy NOT. The remaining members of
each class follow by global complementation and reflection.
\end{proof}

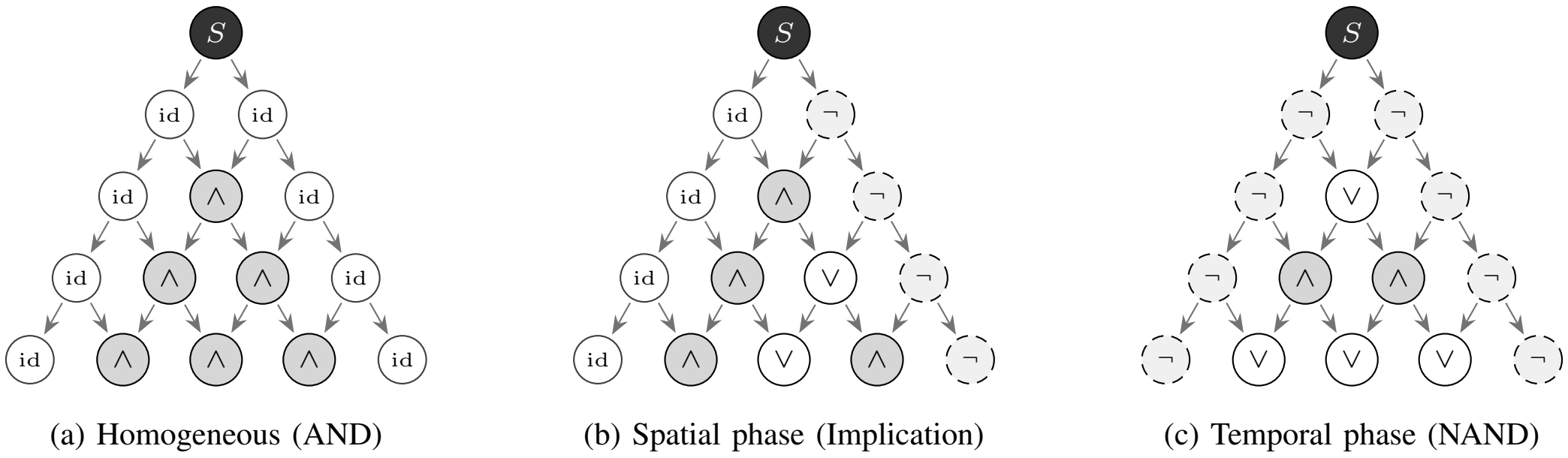
\begin{figure*}[t]
\centering
\begin{tikzpicture}[
  x=0.82cm, y=0.72cm,
  >=Stealth,
  edge/.style={->, thin, draw=black!55, shorten >=1pt, shorten <=1pt},
  root/.style={circle, draw=black, fill=black!80, text=white, inner sep=1pt, minimum size=13pt, font=\scriptsize},
  andn/.style={circle, draw=black, fill=black!16, inner sep=0.5pt, minimum size=13pt, font=\scriptsize},
  orn/.style={circle, draw=black, fill=white, inner sep=0.5pt, minimum size=13pt, font=\scriptsize},
  idb/.style={circle, draw=black!75, fill=white, inner sep=0.5pt, minimum size=12pt, font=\tiny},
  notb/.style={circle, draw=black, densely dashed, fill=black!6, inner sep=0.5pt, minimum size=12pt, font=\tiny}
]
% --- Panel (a): Homogeneous AND ---
\begin{scope}[shift={(0,0)}]
  \node[root] (a00) at (0,0) {$S$};
  \node[idb] (a10) at (-0.5,-1) {$\mathrm{id}$};
  \node[idb] (a11) at ( 0.5,-1) {$\mathrm{id}$};
  \node[idb] (a20) at (-1.0,-2) {$\mathrm{id}$};
  \node[andn] (a21) at ( 0.0,-2) {$\wedge$};
  \node[idb] (a22) at ( 1.0,-2) {$\mathrm{id}$};
  \node[idb] (a30) at (-1.5,-3) {$\mathrm{id}$};
  \node[andn] (a31) at (-0.5,-3) {$\wedge$};
  \node[andn] (a32) at ( 0.5,-3) {$\wedge$};
  \node[idb] (a33) at ( 1.5,-3) {$\mathrm{id}$};
  \node[idb] (a40) at (-2.0,-4) {$\mathrm{id}$};
  \node[andn] (a41) at (-1.0,-4) {$\wedge$};
  \node[andn] (a42) at ( 0.0,-4) {$\wedge$};
  \node[andn] (a43) at ( 1.0,-4) {$\wedge$};
  \node[idb] (a44) at ( 2.0,-4) {$\mathrm{id}$};
  \foreach \k/\kp in {0/1,1/2,2/3,3/4}{
    \foreach \j in {0,...,\k}{
      \pgfmathtruncatemacro{\jp}{\j+1}
      \draw[edge] (a\k\j) -- (a\kp\j);
      \draw[edge] (a\k\j) -- (a\kp\jp);
    }
  }
  \node[font=\footnotesize] at (0,-4.95) {(a) Homogeneous (AND)};
\end{scope}

% --- Panel (b): Spatial checkerboard (Implication) ---
\begin{scope}[shift={(6.1,0)}]
  \node[root] (b00) at (0,0) {$S$};
  \node[idb]  (b10) at (-0.5,-1) {$\mathrm{id}$};
  \node[notb] (b11) at ( 0.5,-1) {$\neg$};
  \node[idb]  (b20) at (-1.0,-2) {$\mathrm{id}$};
  \node[andn] (b21) at ( 0.0,-2) {$\wedge$};
  \node[notb] (b22) at ( 1.0,-2) {$\neg$};
  \node[idb]  (b30) at (-1.5,-3) {$\mathrm{id}$};
  \node[andn] (b31) at (-0.5,-3) {$\wedge$};
  \node[orn]  (b32) at ( 0.5,-3) {$\vee$};
  \node[notb] (b33) at ( 1.5,-3) {$\neg$};
  \node[idb]  (b40) at (-2.0,-4) {$\mathrm{id}$};
  \node[andn] (b41) at (-1.0,-4) {$\wedge$};
  \node[orn]  (b42) at ( 0.0,-4) {$\vee$};
  \node[andn] (b43) at ( 1.0,-4) {$\wedge$};
  \node[notb] (b44) at ( 2.0,-4) {$\neg$};
  \foreach \k/\kp in {0/1,1/2,2/3,3/4}{
    \foreach \j in {0,...,\k}{
      \pgfmathtruncatemacro{\jp}{\j+1}
      \draw[edge] (b\k\j) -- (b\kp\j);
      \draw[edge] (b\k\j) -- (b\kp\jp);
    }
  }
  \node[font=\footnotesize] at (0,-4.95) {(b) Spatial phase (Implication)};
\end{scope}

% --- Panel (c): Temporal checkerboard (NAND) ---
\begin{scope}[shift={(12.2,0)}]
  \node[root] (c00) at (0,0) {$S$};
  \node[notb] (c10) at (-0.5,-1) {$\neg$};
  \node[notb] (c11) at ( 0.5,-1) {$\neg$};
  \node[notb] (c20) at (-1.0,-2) {$\neg$};
  \node[orn]  (c21) at ( 0.0,-2) {$\vee$};
  \node[notb] (c22) at ( 1.0,-2) {$\neg$};
  \node[notb] (c30) at (-1.5,-3) {$\neg$};
  \node[andn] (c31) at (-0.5,-3) {$\wedge$};
  \node[andn] (c32) at ( 0.5,-3) {$\wedge$};
  \node[notb] (c33) at ( 1.5,-3) {$\neg$};
  \node[notb] (c40) at (-2.0,-4) {$\neg$};
  \node[orn]  (c41) at (-1.0,-4) {$\vee$};
  \node[orn]  (c42) at ( 0.0,-4) {$\vee$};
  \node[orn]  (c43) at ( 1.0,-4) {$\vee$};
  \node[notb] (c44) at ( 2.0,-4) {$\neg$};
  \foreach \k/\kp in {0/1,1/2,2/3,3/4}{
    \foreach \j in {0,...,\k}{
      \pgfmathtruncatemacro{\jp}{\j+1}
      \draw[edge] (c\k\j) -- (c\kp\j);
      \draw[edge] (c\k\j) -- (c\kp\jp);
    }
  }
  \node[font=\footnotesize] at (0,-4.95) {(c) Temporal phase (NAND)};
\end{scope}
\end{tikzpicture}
\caption{The three monotone phase normal forms of Proposition~\ref{prop:phase-normal-forms}
on depths $k=0,\ldots,4$. Shaded nodes denote $\wedge$, white nodes denote $\vee$,
solid boundary nodes denote noisy identity ($\mathrm{id}$), and dashed boundary
nodes denote noisy NOT ($\neg$).}
\label{fig:phase-geometries}
\end{figure*}

The phase normal forms (illustrated in Fig.~\ref{fig:phase-geometries})
explain the proof division. In the homogeneous case, the canalizing background
leads directly to the oriented-percolation method of
\cite{MakurMosselPolyanskiy2022}. In the spatial phase, an interface has a
persistent left--right orientation, leading directly to the path metric in
Section~\ref{sec:implication}. In the temporal phase, the monotone rule flips
globally at each row, so no fixed one-row interface orientation persists. The
proof in Section~\ref{sec:nand} therefore returns to time-homogeneous native
NAND coordinates and tracks local pattern energy modulo transport.

\subsection{The affine classes}

The $\BSC(\delta)$ admits the exact copy-versus-random representation
\begin{equation}
\begin{cases}
\text{copy the input},&\text{with probability }1-2\delta,\\
\text{output a fresh fair bit},&\text{with probability }2\delta.
\end{cases}
\label{eq:copy-random}
\end{equation}
Using the same branch choice and the same fresh fair bit couples two copies of
the channel: equal inputs remain equal, and unequal inputs remain unequal only
on the copy branch.

\begin{lemma}[Constant rules]
\label{lem:constant}
For either constant interior rule and every $k\geq0$,
\[
\Delta_k\leq2(1-2\delta)^k.
\]
\end{lemma}

\begin{proof}
Only the two boundary chains can retain source dependence. Under the shared
coupling \eqref{eq:copy-random}, a boundary disagreement survives to depth $k$
only if every edge on its unique length-$k$ path uses copy mode, an event of
probability $(1-2\delta)^k$. A union bound over the two boundaries and the
coupling inequality prove the claim.
\end{proof}

\begin{lemma}[Essentially unary rules]
\label{lem:unary}
For every projection or complemented projection and every $k\geq0$,
\[
\Delta_k\leq(k+1)(1-2\delta)^k.
\]
\end{lemma}

\begin{proof}
Every row coordinate has one deterministic selected ancestral path of length
$k$ to the source. Disagreement at that coordinate requires copy mode on every
selected edge, because deterministic output complementation preserves equality
of coupled inputs. Summing $(1-2\delta)^k$ over the $k+1$ coordinates and
applying the coupling inequality proves the claim.
\end{proof}

Makur, Mossel, and Polyanskiy prove all-noise non-reconstruction for the two
remaining basic mechanisms: common AND for the homogeneous nonlinear class and
common XOR for the affine two-input class
\cite[Theorems~1 and~2]{MakurMosselPolyanskiy2022}. Global complementation
gives OR and XNOR. Bresler, Guo, and Polyanskiy prove that every common gate,
including the spatial and temporal phases, is non-reconstructive for all
sufficiently small positive noise \cite[Sec.~8]{BreslerGuoPolyanskiy2023}.
Sections~\ref{sec:implication} and~\ref{sec:nand} extend those two phases to
the full noise interval with explicit $\Omega(\delta^2)$ exponential decay.
% === END sections/03_reductions.tex ===
% === BEGIN sections/04_implication.tex ===
\section{Exponential Contraction for Implication}
\label{sec:implication}

By reflection and global complementation, the spatial phase in
Proposition~\ref{prop:phase-normal-forms} reduces to
$\IMP(x,y)=\neg x\vee y$.

Bresler, Guo, and Polyanskiy previously proved qualitative
non-reconstruction for this class at sufficiently small noise using a
length-three $u$-only potential
\cite[Sec.~8, Eq.~(29)]{BreslerGuoPolyanskiy2023}. The spatial gauge instead
yields a one-step interface metric valid for every $0<\delta<1/2$, and a
canalizing two-bit boundary reset produces an explicit
$1-2\delta^2$ contraction rate across the entire noise interval.

The proof has a local part and a global part. The local calculation assigns a
future cost to each oriented interior interface and proves strict contraction for
every interior one-bit change. Two-bit boundary windows absorb the exceptional
one-parent updates with reset probability at least $4\delta^2$. Path coupling
combines these generator estimates and iterates them across the expanding
rows.

\subsection{Spatial phase and monotone coupling}

Apply the spatial mask $m_{k,j}=j\bmod2$ from \eqref{eq:imp-mask}. At an odd
interior coordinate, the mask triple in \eqref{eq:gauged-rule} is $(0,1,1)$
and $(x\Rightarrow\neg y)\oplus1=x\wedge y$. At an even interior coordinate,
the mask triple is $(1,0,0)$ and $(\neg x\Rightarrow y)=x\vee y$. Thus the
transformed interior uses OR at even coordinates and AND at odd coordinates. The
left boundary remains noisy identity and the right boundary becomes noisy NOT.
Equation~\eqref{eq:gauge-tv} preserves row total variation, so the analysis
may be carried out in these transformed coordinates, with the boundaries
treated separately from the monotone interior.

Under the shared copy-versus-random coupling \eqref{eq:copy-random}, an
ordered unequal input pair $(0,1)$ produces
\begin{equation}
(0,0),(0,1),(1,1)
\quad\text{with probabilities}\quad
\delta,1-2\delta,\delta.
\label{eq:ordered-bsc-pair}
\end{equation}
Equal input pairs remain equal. Since AND and OR are increasing, this
coupling preserves coordinatewise order at every interior vertex.

The following child distribution applies when precisely one of the two parent pairs is
ordered unequal $(0,1)$ and the other parent pair is a common bit $b$.
Symmetry of AND and OR makes the left- and right-parent cases identical.
Write $(Q^-,Q^+)$ for the two coupled child outputs. Conditioning on the two
independent edge channels gives Table~\ref{tab:imp-child-kernel}.

\begin{table}[t]
\centering
\caption{Ordered child-pair distribution with one changed parent.}
\label{tab:imp-child-kernel}
\renewcommand{\arraystretch}{1.2}
\begin{tabular}{@{}ccccc@{}}
\toprule
Gate & $b$ & $\Prob(Q^-Q^+=00)$ & $\Prob(Q^-Q^+=01)$
& $\Prob(Q^-Q^+=11)$\\
\midrule
AND & $0$ & $1-\delta+\delta^2$ & $\delta(1-2\delta)$ & $\delta^2$\\
AND & $1$ & $2\delta-\delta^2$ & $(1-\delta)(1-2\delta)$
& $\delta(1-\delta)$\\
OR & $0$ & $\delta(1-\delta)$ & $(1-\delta)(1-2\delta)$
& $2\delta-\delta^2$\\
OR & $1$ & $\delta^2$ & $\delta(1-2\delta)$
& $1-\delta+\delta^2$\\
\bottomrule
\end{tabular}
\end{table}

For example, with an AND gate and stable parent $b=0$, both child outputs
equal one only when the stable edge transmits one and the ordered edge pair
equals $(1,1)$, which has probability $\delta^2$. They form $(0,1)$ only when
the stable edge transmits one and the ordered edge pair remains $(0,1)$, which
has probability $\delta(1-2\delta)$. The remaining probability is
$1-\delta+\delta^2$. The other three rows follow by the same two-edge
calculation, or by interchanging zero and one together with AND and OR.

\subsection{Oriented interface mass}

To apply the single-gate distribution in Table~\ref{tab:imp-child-kernel} to full rows
via path coupling, we compare two rows $x^-,x^+\in\{0,1\}^n$ that differ at a
single interior coordinate $i$, with $x_i^-=0$ and $x_i^+=1$. In the next row,
only two children receive this disagreement: the left child at index $i$ (OR if
$i$ is even, AND if $i$ is odd) with stable neighbor $x_{i-1}^-$, and the
right child at index $i+1$ (the opposite gate) with stable neighbor
$x_{i+1}^-$. Each child independently follows the corresponding row of
Table~\ref{tab:imp-child-kernel}.

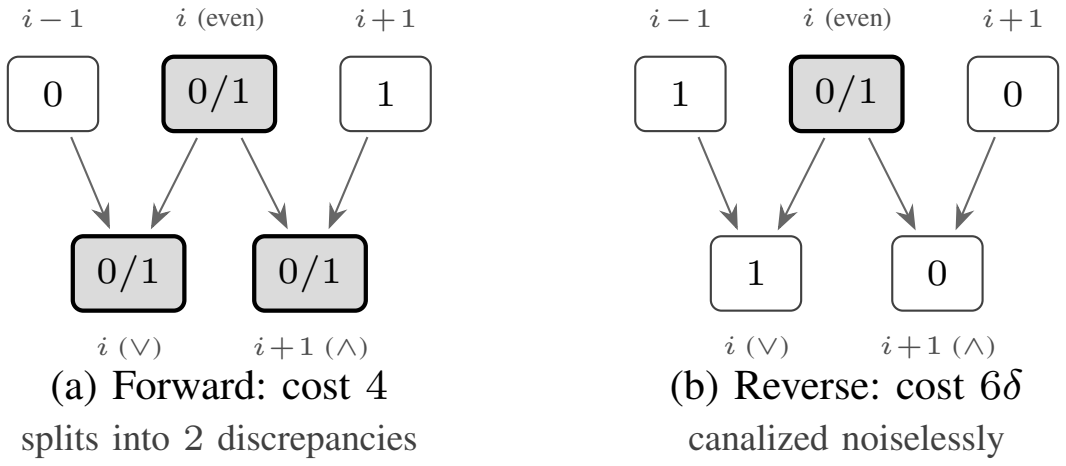
\begin{figure}[t]
\centering
\begin{tikzpicture}[
  x=1.0cm, y=0.95cm,
  >=Stealth,
  edge/.style={->, thin, draw=black!60, shorten >=1pt, shorten <=1pt},
  bit/.style={rectangle, rounded corners=2pt, draw=black!75, fill=white, minimum width=17pt, minimum height=14pt, font=\scriptsize},
  diff/.style={rectangle, rounded corners=2pt, draw=black, thick, fill=black!14, minimum width=21pt, minimum height=14pt, font=\scriptsize\bfseries},
  gate/.style={font=\tiny, text=black!70}
]
% --- Left: Forward interface (p=0, l=0, r=1, cost 4) ---
\begin{scope}[shift={(0,0)}]
  \node[bit]  (fl) at (-1.1, 0) {$0$};
  \node[diff] (fc) at ( 0.0, 0) {$0/1$};
  \node[bit]  (fr) at ( 1.1, 0) {$1$};
  \node[gate, above=1pt of fl] {$i\!-\!1$};
  \node[gate, above=1pt of fc] {$i$ (even)};
  \node[gate, above=1pt of fr] {$i\!+\!1$};

  \node[diff] (fo1) at (-0.60,-1.25) {$0/1$};
  \node[diff] (fo2) at ( 0.60,-1.25) {$0/1$};
  \node[gate, below=1pt of fo1] {$i$ ($\vee$)};
  \node[gate, below=1pt of fo2] {$i\!+\!1$ ($\wedge$)};

  \draw[edge] (fl) -- (fo1);
  \draw[edge] (fc) -- (fo1);
  \draw[edge] (fc) -- (fo2);
  \draw[edge] (fr) -- (fo2);

  \node[font=\footnotesize] at (0,-2.05) {(a) Forward: cost $4$};
  \node[font=\scriptsize, text=black!75] at (0,-2.42) {splits into $2$ discrepancies};
\end{scope}

% --- Right: Reverse interface (p=0, l=1, r=0, cost 6\delta) ---
\begin{scope}[shift={(4.15,0)}]
  \node[bit]  (rl) at (-1.1, 0) {$1$};
  \node[diff] (rc) at ( 0.0, 0) {$0/1$};
  \node[bit]  (rr) at ( 1.1, 0) {$0$};
  \node[gate, above=1pt of rl] {$i\!-\!1$};
  \node[gate, above=1pt of rc] {$i$ (even)};
  \node[gate, above=1pt of rr] {$i\!+\!1$};

  \node[bit] (ro1) at (-0.60,-1.25) {$1$};
  \node[bit] (ro2) at ( 0.60,-1.25) {$0$};
  \node[gate, below=1pt of ro1] {$i$ ($\vee$)};
  \node[gate, below=1pt of ro2] {$i\!+\!1$ ($\wedge$)};

  \draw[edge] (rl) -- (ro1);
  \draw[edge] (rc) -- (ro1);
  \draw[edge] (rc) -- (ro2);
  \draw[edge] (rr) -- (ro2);

  \node[font=\footnotesize] at (0,-2.05) {(b) Reverse: cost $6\delta$};
  \node[font=\scriptsize, text=black!75] at (0,-2.42) {canalized noiselessly};
\end{scope}
\end{tikzpicture}
\caption{Noiseless ($\delta=0$) propagation of a single disagreement $0/1$ at
an even interior site $i$ ($p=0$) in the spatially alternating OR/AND medium.
(a) At a forward interface $(\ell,r)=(0,1)$, neither neighbor canalizes its
child gate, so the disagreement duplicates. (b) At a reverse interface
$(\ell,r)=(1,0)$, both neighbors canalize their child gates, killing the
disagreement unless a noise event occurs.}
\label{fig:imp-interfaces}
\end{figure}

To keep both children strictly away from the two-bit boundary windows handled
in the next subsection, for any row width $n\geq5$ we partition
$\{0,\ldots,n-1\}$ into
\begin{align*}
B_n^{\mathrm L}&=\{0,1\},
&B_n^{\mathrm R}&=\{n-2,n-1\},\\
I_n&=\{2,\ldots,n-3\}.
\end{align*}
For $i\in I_n$, put $p=i\bmod2$ together with the two neighboring bits
$\ell=x_{i-1}^-$ and $r=x_{i+1}^-$, and assign this one-bit transition the
weight
\begin{equation}
w_\delta(p;\ell,r)
=
\begin{cases}
2+3\delta,&\ell=r,\\
4,&(\ell,r)=(p,1-p),\\
6\delta,&(\ell,r)=(1-p,p).
\end{cases}
\label{eq:imp-local-weight}
\end{equation}
Because $w_\delta(p;\ell,r)$ depends only on $p$ and the two unchanged
neighbors $(\ell,r)$, it is symmetric with respect to swapping $x^-$ and
$x^+$. On $(0,1/2)$, all three weights are strictly positive and satisfy
\[
6\delta < 2+3\delta < 4.
\]
Their low-noise scaling comes directly from the phase geometry, illustrated in
Fig.~\ref{fig:imp-interfaces}. In a locally constant neighborhood, one
disagreement represents one interface pair and has leading cost two. At a
forward interface it splits noiselessly into two child
disagreements, giving leading cost four. At a reverse interface, both adjacent
canalizing inputs kill the disagreement at zero noise, so propagation requires
a noise event and carries leading cost $O(\delta)$. The corrections $3\delta$
and $6\delta$ make this bookkeeping strictly dissipative for every positive
noise level.

\begin{lemma}[Local interface contraction]
\label{lem:imp-local}
Let $n\geq5$ and let $x^-,x^+\in\{0,1\}^n$ differ only at a single interior
coordinate $i\in I_n$, with $x_i^-=0$ and $x_i^+=1$. Under the shared coupling
\eqref{eq:ordered-bsc-pair}, transform the lower output row into the upper
output row in $\{0,1\}^{n+1}$ by flipping their disagreeing coordinates one by
one from left to right. All
discrepancies occur in $I_{n+1}$, and the resulting sum of interior edge weights
satisfies
\begin{equation}
\E[\text{output path length}]
\leq w_\delta(p;\ell,r)-S_m(\delta)
\label{eq:local-slack}
\end{equation}
for one of nine explicit polynomials $S_1,\ldots,S_9$ listed in
Appendix~\ref{app:imp-certificate}. Each $S_m$ satisfies
$S_m(\delta)\geq8\delta^2>0$ for all $\delta\in(0,1/2)$.
\end{lemma}

\begin{proof}
Only output children $i$ and $i+1$ depend on input coordinate $i$. Because
$2\leq i\leq n-3$, both $i$ and $i+1$ belong to $I_{n+1}=\{2,\ldots,n-2\}$.
Moreover, the path-metric weights of flips at $i$ and $i+1$ inspect output
coordinates $i-1$ and $i+2$, which satisfy
\[
1\leq i-1 < i+2 \leq n-1.
\]
Thus all four relevant output coordinates $i-1,i,i+1,i+2$ are genuine interior
two-parent AND/OR vertices of row $n+1$ and never encounter the one-parent
boundary rules at $0$ or $n$. Consequently, the parity $p=i\bmod2$ and the
four stable input bits $x_{i-2}^-x_{i-1}^-x_{i+1}^-x_{i+2}^-$ determine the
complete calculation. There are $2\cdot2^4=32$ local configurations, whose one-step drifts
collapse to nine polynomial forms.

Index the four output coordinates relative to $i$ by $j=-1,0,1,2$, write
$Q_j=(Q_j^-,Q_j^+)$ for their ordered coupled output pairs, and put
$D_j=\one_{\{Q_j=(0,1)\}}$. Only $D_0$ and $D_1$ can be nonzero. Flipping
discrepancies from left to right gives the exact realized output path length
\begin{equation}
\begin{aligned}
L(Q_{-1},Q_0,Q_1,Q_2)
&=D_0w_\delta(p;Q_{-1}^-,Q_1^-)\\
&\quad+D_1w_\delta(1-p;Q_0^+,Q_2^-).
\end{aligned}
\label{eq:imp-realized-local-length}
\end{equation}
The upper value $Q_0^+$ appears in the second term because coordinate $i$ has
already been flipped when the path reaches coordinate $i+1$.

Conditional on the five local input bits, the four pairs
$Q_{-1},Q_0,Q_1,Q_2$ are mutually independent because even adjacent children
use distinct directed grid edges. If $\pi_j^\xi$ denotes the distribution of $Q_j$ in
configuration $\xi=(p,x_{i-2}^-,x_{i-1}^-,x_{i+1}^-,x_{i+2}^-)$, then
\begin{equation}
\E_\xi L
=\sum_{q_{-1},q_0,q_1,q_2\in\{00,01,11\}}
L(q_{-1},q_0,q_1,q_2)
\prod_{j=-1}^2\pi_j^\xi(q_j).
\label{eq:imp-context-sum}
\end{equation}
Each factor has degree at most two in $\delta$, and
Table~\ref{tab:imp-child-kernel} supplies the two nontrivial factors.

The mechanism is visible in the bottleneck reverse-interface configuration
$p=0$ and $x_{i-2}^-x_{i-1}^-x_{i+1}^-x_{i+2}^-=0100$. The input edge has
weight $6\delta$. Here $Q_{-1}$ is equal with
$\Prob(Q_{-1}=11)=\delta(1-\delta)$, $Q_0$ follows the OR/$b=1$ row of
Table~\ref{tab:imp-child-kernel}, $Q_1$ follows the AND/$b=0$ row, and $Q_2$
is equal with $\Prob(Q_2=11)=2\delta-\delta^2$. Evaluating the two terms of
\eqref{eq:imp-realized-local-length} yields
\begin{align}
\E[D_0w_\delta(0;Q_{-1}^-,Q_1^-)]
&=2\delta-3\delta^2+5\delta^3-20\delta^4+12\delta^5,
\label{eq:imp-hard-context-left}\\
\E[D_1w_\delta(1;Q_0^+,Q_2^-)]
&=4\delta-12\delta^2+14\delta^3-12\delta^4,
\label{eq:imp-hard-context-right}
\end{align}
so
\[
6\delta-\E L
=15\delta^2-19\delta^3+32\delta^4-12\delta^5
=S_1(\delta).
\]
The order-$\delta$ output terms cancel the $6\delta$ input weight, leaving a
quadratic margin. The other eight margin polynomials in
Appendix~\ref{app:imp-certificate} all have strictly positive linear terms, so
$S_1$ is the bottleneck that sets the $O(\delta^2)$ contraction rate.

Applying \eqref{eq:imp-context-sum} to all $32$ local configurations gives the nine
polynomials and their assignment in Appendix~\ref{app:imp-certificate}.
To obtain a common lower bound across $(0,1/2)$, write $t=2\delta\in(0,1)$ and
convert each margin polynomial $S_m$ to the degree-$d_m$ Bernstein basis
\[
S_m(t/2)=\sum_{j=0}^{d_m}b_{m,j}B_j^{d_m}(t),
\qquad
B_j^d(t)=\binom dj t^j(1-t)^{d-j},
\]
via the identity
$t^k=\binom{d_m}{k}^{-1}\sum_{j=k}^{d_m}\binom{j}{k}B_j^{d_m}(t)$ gives
\begin{equation}
b_{m,j}
=\sum_{k=0}^j c_{m,k}
\frac{\binom jk}{\binom{d_m}k},
\qquad 0\leq j\leq d_m,
\label{eq:power-to-bernstein}
\end{equation}
for $S_m(t/2)=\sum_{k=0}^{d_m}c_{m,k}t^k$.
In particular, the degree-$d_m$ Bernstein expansion of $2t^2$ has coefficients
$2\binom{j}{2}/\binom{d_m}{2}$ (zero for $j<2$). Inspection of
Table~\ref{tab:imp-slacks} shows that
\[
b_{m,j}\geq 2\frac{\binom{j}{2}}{\binom{d_m}{2}}
\qquad\text{for all }1\leq m\leq9,\ 0\leq j\leq d_m.
\]
Since $B_j^{d_m}(t)>0$ on $(0,1)$, this proves
$S_m(\delta)\geq2(2\delta)^2=8\delta^2>0$ on $(0,1/2)$.
\end{proof}

Define
\begin{equation}
s_\delta^{\mathrm{loc}}
=\min_{1\leq m\leq9}S_m(\delta)\geq8\delta^2,
\qquad
q_\delta^{\mathrm{loc}}
=1-\frac{s_\delta^{\mathrm{loc}}}{4}\leq 1-2\delta^2.
\label{eq:local-q}
\end{equation}
Because every interior edge weight is at most four, Lemma~\ref{lem:imp-local}
gives
\begin{equation}
\E[\text{output path length}]
\leq q_\delta^{\mathrm{loc}}w_\delta(p;\ell,r).
\label{eq:bulk-contraction}
\end{equation}

\subsection{Boundary windows and canalizing reset}

For $n\geq5$ and $M>0$, construct a connected undirected weighted graph on
$\{0,1\}^n$ with two types of generating edge:
\begin{enumerate}
\item a one-bit flip at $i\in I_n$, with length
$w_\delta(i\bmod2;x_{i-1},x_{i+1})$, and
\item an arbitrary replacement of one complete two-bit boundary window
$B_n^{\mathrm L}$ or $B_n^{\mathrm R}$, with length $M$.
\end{enumerate}
Because every generating length is positive and symmetric, the induced
shortest-path distance $d_{n,M}^{\mathrm I}$ is a genuine metric on
$\{0,1\}^n$.

\begin{lemma}[Canalizing boundary-window reset]
\label{lem:imp-boundary}
Let $n\geq5$. For input rows $x,x'\in\{0,1\}^n$ differing only in one
complete boundary window ($B_n^{\mathrm L}$ or $B_n^{\mathrm R}$), the shared
copy-versus-random coupling yields output rows $Z,Z'\in\{0,1\}^{n+1}$
satisfying
\begin{equation}
\E d_{n+1,M}^{\mathrm I}(Z,Z')
\leq M(1-4\delta^2)+4.
\label{eq:boundary-reset}
\end{equation}
\end{lemma}

\begin{proof}
First consider the left boundary window $B_n^{\mathrm L}=\{0,1\}$. Only output
coordinates $0,1,2$ depend on input coordinates $0,1$. Output coordinate $0$
receives one BSC edge and agrees in both chains on its random branch, an event
of probability $2\delta$. Output coordinate $1$ is an interior AND gate
receiving two other independent BSC edges. It outputs a common bit regardless
of the input window on the event $E_1$ that either incoming edge takes the
random branch with bit $0$ (which canalizes AND to $0$), or both edges take
the random branch with bit $1$ (producing $1$ in both chains). Because the two
edges are independent,
\[
\Prob(E_1)
=\delta+(1-\delta)\delta+\delta^2
=2\delta.
\]
The three incoming edges to $\{0,1\}$ are distinct, so the new left boundary
window $B_{n+1}^{\mathrm L}=\{0,1\}$ agrees in both chains with probability at
least $(2\delta)(2\delta)=4\delta^2$.

If this reset event fails, one changes $B_{n+1}^{\mathrm L}$ in one boundary-window
edge of length $M$. Outside $B_{n+1}^{\mathrm L}$, only output coordinate $2$
can disagree. Since $n\geq5$, one has $2\in I_{n+1}$, and flipping coordinate
$2$ costs at most four. Hence pathwise
$d_{n+1,M}^{\mathrm I}(Z,Z')\leq M\one_{\{\text{reset fails}\}}+4$, and taking
expectations gives \eqref{eq:boundary-reset}.

Now consider the right boundary window $B_n^{\mathrm R}=\{n-2,n-1\}$. Only
output coordinates $n-2,n-1,n$ depend on it, and the new right boundary window
is $B_{n+1}^{\mathrm R}=\{n-1,n\}$. Output coordinate $n$ applies noisy NOT to
one edge and agrees on its random branch (probability $2\delta$) because both
chains apply the same deterministic complement to the same shared random bit.
Output coordinate $n-1$ is an interior AND gate (if $n-1$ is odd) or OR gate
(if $n-1$ is even) receiving two other independent edges. The same event
(either incoming edge transmits the canalizing bit on the random branch, or
both transmit the non-canalizing bit on the random branch) forces agreement
with probability $\delta+(1-\delta)\delta+\delta^2=2\delta$. Independence
again gives reset probability at least $4\delta^2$. Outside
$B_{n+1}^{\mathrm R}$, only output coordinate $n-2\in I_{n+1}$ can disagree,
with interior flip cost at most four, giving \eqref{eq:boundary-reset}.
\end{proof}

To turn the additive bound \eqref{eq:boundary-reset} into a multiplicative
contraction of the boundary edge length $M$, rewrite its right-hand side as
$M(1-4\delta^2+4/M)$, which is strictly less than $M$ whenever
\begin{equation}
M>\frac{1}{\delta^2}.
\label{eq:M-choice}
\end{equation}
For any such $M$, combining the interior factor \eqref{eq:local-q} with this
boundary factor gives the common contraction rate
\begin{equation}
q_{\delta,M}^{\mathrm I}
=\max\left\{
q_\delta^{\mathrm{loc}},\,
1-4\delta^2+\frac4M
\right\}<1.
\label{eq:global-q-imp}
\end{equation}
In particular, taking $M=2/\delta^2$ matches the two terms and gives the
uniform bound
\begin{equation}
q_{\delta,2/\delta^2}^{\mathrm I}\leq 1-2\delta^2
\qquad\text{for all }\delta\in(0,1/2).
\label{eq:imp-explicit-q}
\end{equation}

\subsection{Path coupling on expanding rows}

Combining the interior contraction \eqref{eq:bulk-contraction} with the
boundary-window bound \eqref{eq:boundary-reset} yields the uniform factor
$q_{\delta,M}^{\mathrm I}$ in \eqref{eq:global-q-imp}--\eqref{eq:imp-explicit-q}
on every generating edge of $d_{n,M}^{\mathrm I}$. Path coupling now extends
this contraction to arbitrary pairs of rows. Let $K_n$ be the one-row
transition kernel from $\{0,1\}^n$ to $\{0,1\}^{n+1}$ in the transformed
spatial AND/OR medium.

\begin{lemma}[One-row Wasserstein contraction]
\label{lem:imp-wasserstein}
For every $n\geq5$, every $M>1/\delta^2$, and every $x,x'\in\{0,1\}^n$,
\begin{equation}
W_{d_{n+1,M}^{\mathrm I}}
\bigl(K_n(x,\cdot),K_n(x',\cdot)\bigr)
\leq q_{\delta,M}^{\mathrm I}d_{n,M}^{\mathrm I}(x,x').
\label{eq:imp-wasserstein}
\end{equation}
\end{lemma}

\begin{proof}
First consider a generating edge $(x,x')$. If it is an interior flip at $i\in I_n$,
order the pair so $x_i^-=0$ and $x_i^+=1$. Symmetry of $W_d$ and
\eqref{eq:bulk-contraction} give
\begin{align*}
W_{d_{n+1,M}^{\mathrm I}}\bigl(K_n(x,\cdot),K_n(x',\cdot)\bigr)
&\leq q_\delta^{\mathrm{loc}}w_\delta(i\bmod2;x_{i-1},x_{i+1})\\
&\leq q_{\delta,M}^{\mathrm I}d_{n,M}^{\mathrm I}(x,x').
\end{align*}
If $x$ and $x'$ differ only in one boundary window (a generating edge of
length $M$), Lemma~\ref{lem:imp-boundary} and
\eqref{eq:global-q-imp} give
\[
W_{d_{n+1,M}^{\mathrm I}}\bigl(K_n(x,\cdot),K_n(x',\cdot)\bigr)
\leq M\Bigl(1-4\delta^2+\frac4M\Bigr)
\leq q_{\delta,M}^{\mathrm I}M.
\]

For arbitrary $x,x'\in\{0,1\}^n$, let
$x=x^{(0)},x^{(1)},\ldots,x^{(r)}=x'$ be a shortest generating path and put
$\nu_a=K_n(x^{(a)},\cdot)$. The Wasserstein triangle inequality yields
\begin{align*}
W_{d_{n+1,M}^{\mathrm I}}(\nu_0,\nu_r)
&\leq\sum_{a=1}^r
W_{d_{n+1,M}^{\mathrm I}}(\nu_{a-1},\nu_a)\\
&\leq q_{\delta,M}^{\mathrm I}
\sum_{a=1}^r d_{n,M}^{\mathrm I}(x^{(a-1)},x^{(a)})\\
&=q_{\delta,M}^{\mathrm I}d_{n,M}^{\mathrm I}(x,x').
\end{align*}
This is the path-coupling principle \cite{BubleyDyer1997,LevinPeresWilmer2009}
applied to the expanding-row kernels, where the edgewise couplings need not be
realized simultaneously.
\end{proof}

\begin{theorem}[Exponential implication decay]
\label{thm:implication}
For every $\delta\in(0,1/2)$ and every $M>1/\delta^2$, common implication
satisfies
\begin{equation}
\Delta_k
\leq C_{\delta,M}\bigl(q_{\delta,M}^{\mathrm I}\bigr)^k
\qquad\text{for all }k\geq0,
\label{eq:imp-final-rate}
\end{equation}
with an explicit finite constant $C_{\delta,M}$. In particular, taking
$M=2/\delta^2$ gives
\[
\Delta_k\leq C_\delta^{\mathrm I}(1-2\delta^2)^k
\qquad\text{for all }k\geq0.
\]
\end{theorem}

\begin{proof}
Recall that $\mu_{k,s}=P_{Z_k\mid S=s}$ is the transformed row distribution at depth
$k$. Start at depth $k=4$ (row width $n=5$) and put
\[
D_{\delta,M}
=W_{d_{5,M}^{\mathrm I}}(\mu_{4,1},\mu_{4,0})
\leq 2M+4,
\]
since any two five-bit rows differ by changing $B_5^{\mathrm L}$, coordinate
$2\in I_5$, and $B_5^{\mathrm R}$. Iterating Lemma~\ref{lem:imp-wasserstein}
through the successive kernels $K_5,\ldots,K_k$ gives, for every $k\geq4$,
\begin{equation}
W_{d_{k+1,M}^{\mathrm I}}(\mu_{k,1},\mu_{k,0})
\leq D_{\delta,M}
\bigl(q_{\delta,M}^{\mathrm I}\bigr)^{k-4}.
\label{eq:imp-iterated-wasserstein}
\end{equation}
On $(0,1/2)$, $M>1/\delta^2>4>2+3\delta>6\delta$, so the minimum
generating-edge length is exactly $m_{\delta,M}=6\delta>0$. Hence
$\one_{\{x\neq x'\}}\leq d_{n,M}^{\mathrm I}(x,x')/(6\delta)$, which implies
\[
\lVert\mu-\nu\rVert_{\mathrm{TV}}
\leq\frac{W_{d_{n,M}^{\mathrm I}}(\mu,\nu)}{6\delta}
\]
for any two row distributions $\mu,\nu$ on $\{0,1\}^n$. Combining this with
\eqref{eq:imp-iterated-wasserstein} and gauge invariance \eqref{eq:gauge-tv}
gives $\Delta_k\leq (D_{\delta,M}/(6\delta))(q_{\delta,M}^{\mathrm I})^{k-4}$
for every $k\geq4$. Since $\Delta_k\leq1$ for $0\leq k\leq3$, equation
\eqref{eq:imp-final-rate} holds for all $k\geq0$ with
\[
C_{\delta,M}
=\max\left\{
\bigl(q_{\delta,M}^{\mathrm I}\bigr)^{-3},
\frac{D_{\delta,M}}{6\delta}
\bigl(q_{\delta,M}^{\mathrm I}\bigr)^{-4}
\right\}.
\]
Substituting $M=2/\delta^2$ and \eqref{eq:imp-explicit-q} yields the final
bound.
\end{proof}

Global complementation and reflection transfer the identical exponential bound
to all four gates in the asymmetric implication orbit.
% === END sections/04_implication.tex ===
% === BEGIN sections/05_nand.tex ===
\section{NAND: A Linear Integer Pattern Energy for the Temporal Phase}
\label{sec:nand}

The NAND argument builds on the cyclic-potential framework of
\cite{MakurMosselPolyanskiy2022} and the small-noise length-three construction
of \cite[Sec.~8, Eq.~(28)]{BreslerGuoPolyanskiy2023}. Under the temporal
gauge of Proposition~\ref{prop:phase-normal-forms}, NAND alternates globally
between AND and OR across rows, so no fixed interface orientation persists from
one row to the next (unlike the spatially alternating medium of
Section~\ref{sec:implication}). We therefore work directly in time-homogeneous
native NAND coordinates.

The section proceeds in four steps. First, the ternary coupling yields a
Markov chain on $\{0,1,u\}$-valued rows whose local evolution is governed by
an explicit degree-six expectation operator on length-three words. Second, we explain why rank-one, rank-two, and noise-independent rank-three
potentials fail at small noise. We then construct a left--right symmetric,
linear-in-$\delta$ rank-three integer energy $W_\delta$ and certify its
$1-\delta^2$ contraction across $(0,1/2)$ via one quadratic coboundary and
exact Bernstein certificates. Third,
three-site boundary admissibility and three-stage sequential boundary coupling
transfer this cyclic contraction to finite expanding rows, yielding
$\Delta_k\leq C_\delta^{\mathrm N}(1-\delta^2)^k$ for every $k\geq0$ and
$\delta\in(0,1/2)$. Finally, exact cyclic identities establish sharpness in
rank, degree, and quadratic scaling within the class of $u$-only cyclic
potentials.

\subsection{Three-state NAND coupling}

Run two coupled copies $X_k^{(0)}$ and $X_k^{(1)}$ of the NAND grid
initialized from source bits $S=0$ and $S=1$, sharing the same
copy-versus-random BSC edge randomness \eqref{eq:copy-random}. Rather than
tracking all four ordered pairs $\{(0,0),(1,1),(0,1),(1,0)\}$ at each site,
following \cite{MakurMosselPolyanskiy2022} we merge both disagreeing pairs
$(0,1)$ and $(1,0)$ into a single unresolved symbol $u$ and encode the pair of
rows as one ternary process over
\[
\Y=\{0,1,u\}.
\]
Here $0$ and $1$ record sites where both copies are guaranteed to agree on that
bit, while $u$ conservatively marks a site that may still disagree. Starting
from $Y_{0,0}=u$, a shared edge $\BSC(\delta)$ acts on $\Y$ by
\begin{equation}
\begin{array}{c|ccc}
&0&1&u\\
\hline
0&1-\delta&\delta&0\\
1&\delta&1-\delta&0\\
u&\delta&\delta&1-2\delta
\end{array}
\label{eq:ternary-bsc}
\end{equation}
where rows are input symbols and columns are output symbols. The conservative
NAND rule on $\Y$ is
\[
\NAND(0,\cdot)=\NAND(\cdot,0)=1,
\qquad
\NAND(1,1)=0,
\]
and all remaining pairs containing $u$ map to $u$. For parent symbols
$A,B\in\Y$ and their interior child $C\in\Y$, write the conditional channel as
\[
P_{C\mid A,B}(c\mid a,b)=:q_\delta(a,b;c),
\qquad a,b,c\in\Y.
\]
Combining two independent transmissions from \eqref{eq:ternary-bsc} with the
conservative NAND rule gives the local kernel
\begin{equation}
\begin{array}{c|ccc}
(a,b)&q_\delta(a,b;0)&q_\delta(a,b;1)&q_\delta(a,b;u)\\
\hline
00&\delta^2&1-\delta^2&0\\
01&\delta(1-\delta)&\delta+(1-\delta)^2&0\\
0u&\delta^2&\delta+(1-\delta)^2&\delta(1-2\delta)\\
10&\delta(1-\delta)&\delta+(1-\delta)^2&0\\
11&(1-\delta)^2&2\delta-\delta^2&0\\
1u&\delta(1-\delta)&2\delta-\delta^2&(1-\delta)(1-2\delta)\\
u0&\delta^2&\delta+(1-\delta)^2&\delta(1-2\delta)\\
u1&\delta(1-\delta)&2\delta-\delta^2&(1-\delta)(1-2\delta)\\
uu&\delta^2&2\delta-\delta^2&1-2\delta
\end{array}
\label{eq:nand-local-kernel}
\end{equation}
For instance, from input $(1,u)$ the output remains $u$ exactly when the
$u$-edge uses copy mode (probability $1-2\delta$) and the $1$-edge
transmits $1$ (probability $1-\delta$), giving $(1-\delta)(1-2\delta)$. It is
$0$ with probability $\delta(1-\delta)$ and $1$ with the remaining probability
$2\delta-\delta^2$. Note that $q_\delta(a,b;c)=q_\delta(b,a;c)$, each row of
\eqref{eq:nand-local-kernel} sums to one, and
\begin{equation}
\begin{aligned}
q_\delta(a,b;0)+q_\delta(a,b;1)
&=1-q_\delta(a,b;u)\geq 2\delta\\
&\qquad\text{for all }a,b\in\Y.
\end{aligned}
\label{eq:nand-binary-floor}
\end{equation}
This uniform $2\delta$ floor drives the sequential boundary coupling below.

Let $Y_k=(Y_{k,0},\ldots,Y_{k,k})\in\Y^{k+1}$ be the coupled row at depth $k$,
with boundary updates \eqref{eq:ternary-bsc} and interior updates
\eqref{eq:nand-local-kernel}, and define
\begin{equation}
N_k=N(Y_k)=\sum_{j=0}^k\one_{\{Y_{k,j}=u\}}.
\label{eq:Nk}
\end{equation}
By construction, $Y_{k,j}\in\{0,1\}$ implies $X_{k,j}^{(0)}=X_{k,j}^{(1)}=Y_{k,j}$.
Hence $N_k=0$ forces $X_k^{(0)}=X_k^{(1)}$, giving
$\Delta_k\leq\Prob(X_k^{(0)}\neq X_k^{(1)})\leq\Prob(N_k>0)$.

\subsection{Counting forms and cyclic energy}

Following \cite{MakurMosselPolyanskiy2022,BreslerGuoPolyanskiy2023}, for a
word $v\in\Y^s$, let $\{v\}(y)$ denote the number of ordinary
(nonwrapping) occurrences of $v$ in a finite word $y$. A finite counting form
is $w=\sum_v\alpha_v\{v\}$. Its rank is the maximum word length with nonzero
coefficient, and it is $u$-only if every word with nonzero coefficient
contains at least one $u$. Intuitively, a $u$-only counting form refines the
raw count $N(y)=\{u\}(y)$ by weighting unresolved sites according to their
surrounding local patterns, since some neighborhoods propagate $u$ much more
strongly than others.

For a counting form $w$ of rank $r$ and a word $y$ of length $n\geq r$, write
$w[y]$ for the cyclic evaluation, in which occurrences wrap modulo $n$. For
two forms of
rank at most $r$, write $w_1\cycgeq w_2$ (equivalently $w_2\cycleq w_1$) when
$w_1[y]\geq w_2[y]$ for every cyclic word $y$ of length at least $r$. Note
that repeating any cyclic word $y$ $m$ times multiplies both evaluations by
$m$, so $w_1\cycgeq w_2$ is equivalent to $w_1[y]\geq w_2[y]$ for every
nonempty cyclic word $y$ of any length.

Let $\mathcal C_\delta$ be the one-step conditional-expectation operator
induced by the coupled interior NAND update, so that
$(\mathcal C_\delta w)[y]=\E[w[Y']\mid Y=y]$ for a cyclic row $y$ and its
one-step successor $Y'$. For a parent window $z=z_0z_1\cdots z_s\in\Y^{s+1}$
and child window $v=v_1\cdots v_s\in\Y^s$, the $s$ child sites use disjoint
directed edge noises and are conditionally independent given $U_0^s=z$:
\begin{equation}
P_{V_1^s\mid U_0^s}(v\mid z)
=\prod_{i=1}^s q_\delta(z_{i-1},z_i;v_i).
\label{eq:nand-window-transition}
\end{equation}
Hence for a pure-rank-$s$ form with coefficient vector
$\alpha=(\alpha_v)_{v\in\Y^s}$, the coefficient of $\{z\}$ in
$\mathcal C_\delta w$ is
\begin{equation}
(C_s(\delta)\alpha)_z
=\sum_{v\in\Y^s}\alpha_v
\prod_{i=1}^s q_\delta(z_{i-1},z_i;v_i).
\label{eq:nand-expectation-matrix}
\end{equation}
Each factor in \eqref{eq:nand-window-transition} has degree at most two in
$\delta$, so every entry of $C_s(\delta)$ has degree at most $2s$. For $s=3$,
$C_3(\delta)$ is an $81\times27$ degree-six matrix:
\begin{equation}
[C_3(\delta)]_{abcd,xyz}
=q_\delta(a,b;x)q_\delta(b,c;y)q_\delta(c,d;z).
\label{eq:C3-entry}
\end{equation}

For comparison with prior work and Theorem~\ref{thm:rank-minimality}, we recall
the following result.

\begin{proposition}[NAND sufficient criterion
{\cite[Theorem~3]{MakurMosselPolyanskiy2022}}]
\label{prop:mmp-nand}
Fix $\delta\in(0,1/2)$. Suppose there are $r\geq2$, a finite-rank $u$-only
form $w_\delta$ of rank at most $r-1$, and $C(\delta)>0$ such that
\begin{equation}
w_\delta\cycgeq\mathcal C_\delta w_\delta,
\qquad
w_\delta\cycgeq C(\delta)\{u\}.
\label{eq:mmp-criterion}
\end{equation}
Then common-NAND broadcasting is impossible.
\end{proposition}

In other words, \eqref{eq:mmp-criterion} requires two properties of $w_\delta$:
it must be non-increasing in one-step expectation and dominate the
unresolved-site count $\{u\}$. Bresler--Guo--Polyanskiy \cite[Sec.~8, Eq.~(28)]{BreslerGuoPolyanskiy2023}
constructed a rational rank-three $u$-only potential (affine numerator over an
affine denominator) proving \eqref{eq:mmp-criterion} on some small-noise
interval $(0,\epsilon)$. The construction below gives an explicit linear
integer family in the same rank-three cone, certified directly for
multiplicative contraction on all of $[0,1/2]$ and yielding exponential
complete-row decay without importing Proposition~\ref{prop:mmp-nand}.

\subsection{Why lower ranks and constant potentials fail}
\label{subsec:nand-hierarchy}

Before writing down the rank-three energy $W_\delta$, it is instructive to see
why simpler $u$-only potentials fail at low noise. The formal obstructions are
proved in Proposition~\ref{prop:rank-obstruction} and
Appendix~\ref{app:rank-minimality}, and the noiseless ($\delta=0$) cyclic
orbits already reveal the exact mechanism at each rank, summarized in
Table~\ref{tab:nand-hierarchy}.

\begin{table}[t]
\centering
\footnotesize
\setlength{\tabcolsep}{4pt}
\caption{Hierarchy of $u$-only cyclic NAND potentials at low noise.}
\label{tab:nand-hierarchy}
\renewcommand{\arraystretch}{1.15}
\begin{tabular}{@{}lll@{}}
\toprule
Potential class & Noiseless orbit & Behavior as $\delta\downarrow0$\\
\midrule
Rank $1$: $\{u\}$ & $1u1\leftrightarrow 0uu$ & fails below $(3-\sqrt{5})/4$\\
Rank $2$ & $01u1\mapsto 1uu1$ & fails on $(0,1/9]$, ok at $1/8$\\
Rank $3$, deg.\ $0$ & $00uuu\leftrightarrow 11uu1$ & fails on every $(0,\epsilon)$\\
Rank $3$, deg.\ $1$ & neutral at $\delta=0$ & $(1-\delta^2)$ on $[0,1/2]$\\
\bottomrule
\end{tabular}
\end{table}

\smallskip
\noindent\textbf{Rank one ($N=\{u\}$).}
The most natural first candidate is the bare unresolved-site count $N(y)$. At
$\delta=0$, however, conservative NAND maps the length-three cyclic word
$1u1$ (adjacent pairs $1u,u1,11$) to $0uu$ (outputs $u,u,0$), and maps $0uu$
(pairs $0u,uu,u0$) back to $1u1$ (outputs $1,u,1$):
\begin{equation}
[1u1]\;\longleftrightarrow\;[0uu],
\qquad
N[1u1]=1,\quad N[0uu]=2.
\label{eq:breather-r1}
\end{equation}
Because $N$ jumps from $1$ to $2$ in one noiseless step, bare site counting
cannot decrease on every cyclic word at small noise (indeed,
Part~1 of Theorem~\ref{thm:rank-minimality} shows rank one fails throughout
$(0,\frac{3-\sqrt{5}}{4})$). By contrast, the zero-noise endpoint $W_0$ defined
below assigns $W_0[1u1]=W_0[0uu]=4$, recognizing both phases of the orbit as
dynamically equivalent.

\smallskip
\noindent\textbf{Rank two ($\{0u\},\{1u\},\{uu\},\ldots$).}
To repair \eqref{eq:breather-r1}, one must penalize non-canalizing $1$-flanks
via $\{1u\}+\{u1\}$ so that $1u1$ pays in advance for its two unresolved
children. Even with arbitrary length-two weights, however, noiseless NAND maps
the four-periodic word $01u1$ (pairs $01,1u,u1,10$) to $1uu1$ (pairs
$1u,uu,u1,11$):
\begin{equation}
[01u1]\;\longmapsto\;[1uu1].
\label{eq:obstruction-r2}
\end{equation}
This step preserves every $\{1u\}$, $\{u1\}$, $\{0u\}$, and $\{u0\}$ count
while creating one $\{uu\}$ pair. The non-increasing condition at $\delta=0$
requires $w[01u1]\geq(\mathcal C_0 w)[01u1]=w[1uu1]$, yet any rank-two
$u$-only form satisfies $w[01u1]-w[1uu1]=-\alpha_{uu}\leq -C<0$ because
$w\cycgeq C\{u\}$ evaluated on $[u]$ forces $\alpha_{uu}\geq C>0$. Part~2 of Theorem~\ref{thm:rank-minimality} turns this local
obstruction into an exact impossibility proof on $(0,1/9]$, while an explicit
witness shows rank two becomes feasible by $\delta=1/8$.

\smallskip
\noindent\textbf{Noise-independent rank three and the $O(\delta^2)$ ceiling.}
Passing to rank three allows the counterterm $\{01u\}+\{u10\}$ to see the
canalizing $0$ adjacent to $1u$ in $01u1$, paying for the newly created $uu$
pair in \eqref{eq:obstruction-r2}. Yet even at rank three, the five-periodic
noiseless period-two orbit
\begin{equation}
\begin{aligned}
[00uuu]&\longleftrightarrow[11uu1],\\
N[00uuu]&=3,\qquad N[11uu1]=2,
\end{aligned}
\label{eq:breather-r3}
\end{equation}
imposes two further structural constraints (proved in
Parts~3 and~4 of Theorem~\ref{thm:rank-minimality}). First, no $\delta$-independent
rank-three $u$-only potential can survive first-order noise perturbations on
any $(0,\epsilon)$, forcing at least linear dependence on $\delta$. Second,
combining $[00uuu]+[11uu1]$ with the fixed point $[u]\mapsto[u]$ annihilates
both the $\delta^0$ and $\delta^1$ drift terms of every rank-three $u$-only
form along an explicit seven-word cycle combination, capping the coercive
drift of any uniformly bounded rank-three family at $O(\delta^2)$. Under $W_0$
below, $W_0[00uuu]=W_0[11uu1]=6$, and adding the linear $2\delta$ correction
$W_1$ turns all noiseless neutral cycles strictly contractive at rate
$1-\delta^2$ across $[0,1/2]$.

\subsection{The linear integer energy and its dynamical meaning}

Put $t=2\delta\in[0,1]$ and define the symmetric pure-rank-three $u$-only
potential
\begin{equation}
W_\delta(abc)
=(1-2\delta)W_0(abc)+2\delta W_1(abc),
\qquad abc\in\Y^3,
\label{eq:nand-potential}
\end{equation}
where the integer endpoint controls $W_0,W_1:\Y^3\to\{0,1,2,3\}$ are
\begin{align}
W_0(abc)
&=2\,\one_{\{b=u\}}
 +\one_{\{bc=1u\}}
 +\one_{\{ab=u1\}} \notag\\
&\quad+\one_{\{abc\in\{01u,u10\}\}},
\label{eq:W0-def}\\
W_1(abc)
&=2\,\one_{\{b=u\}}
 +\one_{\{abc=0u0\}} \notag\\
&\quad+\one_{\{abc\in\{10u,u01\}\}}
 +2\,\one_{\{abc\in\{11u,u11\}\}}.
\label{eq:W1-def}
\end{align}
Equivalently, as a counting form,
\begin{equation}
\begin{aligned}
W_\delta
&=\underbrace{2\{u\}}_{\text{base count}}
 +(1-2\delta)\Bigl(
   \underbrace{\{1u\}+\{u1\}}_{\substack{\text{non-canalizing}\\\text{$1$-flanks}}}
   +\underbrace{\{01u\}+\{u10\}}_{\substack{\text{fix for}\\01u1\mapsto 1uu1}}
 \Bigr)\\
&\quad+2\delta\underbrace{\bigl(\{0u0\}+\{10u\}+\{u01\}+2\{11u\}+2\{u11\}\bigr)}_{\text{first-order noise correction}},
\end{aligned}
\label{eq:nand-pattern-form}
\end{equation}
with $\{u\}$ anchored on $(*,u,*)$, $\{1u\}$ on $(*,1,u)$, and $\{u1\}$ on
$(u,1,*)$. Both $W_0$ and $W_1$ vanish on $\{0,1\}^3$ and are left--right
symmetric: $W_\delta(cba)=W_\delta(abc)$ for all $abc\in\Y^3$. Their values on
all twelve symmetric $u$-containing orbits are listed in
Table~\ref{tab:nand-controls} of Appendix~\ref{app:nand-certificate}.

Each term in \eqref{eq:nand-pattern-form} corresponds to a concrete local
obstruction of NAND:
\begin{itemize}
\item $2\{u\}$ gives the base unresolved-site count.
\item $\{1u\}+\{u1\}$ prices non-canalizing $1$-flanks. Because
$\NAND(1,u)=u$, the noiseless period-two orbit
$1u1\mapsto 0uu\mapsto 1u1$ doubles a $1$-flanked unresolved symbol in one
step, forcing $W_0[1u1]=2W_0[u]$.
\item $\{01u\}+\{u10\}$ is the exact rank-three counterterm repairing the
rank-two obstruction $01u1\mapsto 1uu1$ of
Part~2 of Proposition~\ref{prop:rank-obstruction}: it adds $+2$ on $01u1$ to pay for
the newly created $uu$ pair.
\item The linear $2\delta$ correction cures the $-4\delta$ first-order defect
of $W_0$ along the noiseless neutral cycles $111u$ and $11u1$, while the
isolated-$u$ term $2\delta\{0u0\}$ raises the direct quadratic contraction
constant to unity. (Omitting $2\delta\{0u0\}$ leaves four pattern terms with
controls in $\{0,1,2\}$ and still satisfies the certificate below with
contraction factor $1-\frac{7}{8}\delta^2$.)
\end{itemize}

Two-sided domination follows directly from \eqref{eq:W0-def}--\eqref{eq:W1-def}
without any domination coboundary.

\begin{lemma}[Elementary two-sided energy bounds]
\label{lem:nand-domination}
For every $\delta\in[0,1/2]$ and every cyclic word $y$ of length at least
three,
\begin{equation}
2N(y)\leq W_\delta[y]\leq 6N(y).
\label{eq:W-N-cyclic}
\end{equation}
The same bounds $2N(y)\leq W_\delta(y)\leq 6N(y)$ hold for ordinary evaluation
on every finite word $y=y_0\cdots y_k$ ($k\geq5$) whose first three and last
three symbols are binary.
\end{lemma}

\begin{proof}
By convexity in $t=2\delta\in[0,1]$, it suffices to check $W_0$ and $W_1$
separately. Every triple with middle symbol $u$ has $W_0(auc)\geq2$ and
$W_1(auc)\geq2$, and all weights are nonnegative, so both $W_0[y]$ and
$W_1[y]$ are at least $2N(y)$.

For the upper bound, assign each pattern occurrence in \eqref{eq:nand-pattern-form}
to the unique coordinate $i$ where its symbol $u$ appears. Under $W_0$, coordinate $i$ contributes
$2$ to $2\{u\}$, at most $1+1=2$ to $\{1u\}+\{01u\}$ (from $y_{i-2}y_{i-1}$),
and at most $1+1=2$ to $\{u1\}+\{u10\}$ (from $y_{i+1}y_{i+2}$), giving at most
$6$ per unresolved site. Under $W_1$, if $y_{i-1}y_{i+1}=00$ then $y_{i-1}=0$
excludes $11u$ and $y_{i+1}=0$ excludes $u11$, so coordinate $i$ contributes at
most $2+1+1+1=5\leq6$. If $y_{i-1}y_{i+1}\neq00$ then $\{0u0\}$ contributes
$0$, while the mutually exclusive left patterns $\{10u,11u\}$ and right
patterns $\{u01,u11\}$ each contribute at most $2$, giving at most $2+2+2=6$.
Summing over all coordinates $i$ with $y_i=u$ proves \eqref{eq:W-N-cyclic}.
When the first three and last three symbols of $y$ are binary, every wrapping
length-three window is binary and contributes zero, so $W_\delta(y)=W_\delta[y]$.
\end{proof}

\subsection{Direct multiplicative contraction via one quadratic coboundary}

To certify the global cyclic contraction
$\mathcal C_\delta W_\delta\cycleq(1-\delta^2)W_\delta$ directly without
splitting drift and domination, we redistribute energy locally between adjacent
overlapping windows via a telescoping coboundary whose cyclic sum vanishes.
Introduce the anti-symmetric length-three basis
\[
\Delta_{abc}(v):=\one_{\{v=abc\}}-\one_{\{v=cba\}},
\qquad v\in\Y^3,
\]
and define the single quadratic coboundary $h_\delta:\Y^3\to\mathbb R$ by
\begin{equation}
\begin{aligned}
h_\delta
&:=\frac{1}{2}(1-2\delta)^2\Delta_{11u}
 -3\delta^2\Delta_{00u}\\
&\quad-\delta(1-2\delta)\bigl(
 \Delta_{00u}+\Delta_{01u}+\Delta_{0u1}\bigr)\\
&\quad-\delta(1-2\delta)\bigl(
 \Delta_{10u}+\Delta_{11u}+2\Delta_{0uu}
 \bigr).
\end{aligned}
\label{eq:nand-coboundary}
\end{equation}
Thus $h_\delta$ is anti-symmetric ($h_\delta(cba)=-h_\delta(abc)$) and vanishes
on every palindrome, on $1uu$ and $uu1$, and on all binary words. In the
degree-two Bernstein basis $B_k^2(t)=\binom2k t^k(1-t)^{2-k}$ ($t=2\delta$),
$h_\delta(t/2)=\sum_{k=0}^2 B_k^2(t)h_k$ has only eight nonzero entries on
$w<\operatorname{rev}(w)$ (where $\operatorname{rev}(abc)=cba$ and $<$ denotes
lexicographic order $0<1<u$), all multiples of $1/4$:
\begin{equation}
\begin{aligned}
h_0(11u)&=\tfrac12,
\qquad
h_1(0uu)=-\tfrac12,
\qquad
h_2(00u)=-\tfrac34,\\
h_1(00u)&=h_1(01u)=h_1(0u1)=h_1(10u)=h_1(11u)=-\tfrac14,
\end{aligned}
\label{eq:nand-coboundary-bernstein}
\end{equation}
with all remaining entries zero on $w<\operatorname{rev}(w)$.

For every four-letter word $abcd\in\Y^4$, define the symmetric local
contraction polynomial
\begin{equation}
\begin{aligned}
G_{abcd}(\delta)
&:=\frac{1-\delta^2}{2}\bigl(W_\delta(abc)+W_\delta(bcd)\bigr)\\
&\quad-(\mathcal C_\delta W_\delta)(abcd)
 +h_\delta(abc)-h_\delta(bcd).
\end{aligned}
\label{eq:G-abcd}
\end{equation}
Because $C_3(\delta)$ has degree six and $W_\delta$ has degree one, while
$(1-\delta^2)W_\delta$ has degree three and $h_\delta$ has degree two, each
$G_{abcd}(\delta)$ is a polynomial of degree at most seven in $\delta$.
Moreover:
\begin{itemize}
\item if $abcd\in\{0,1\}^4$, then every term in \eqref{eq:G-abcd} vanishes
identically, so $G_{abcd}\equiv0$, and
\item by left--right symmetry of $W_\delta$ and $q_\delta$ together with
anti-symmetry of $h_\delta$,
\begin{align*}
h_\delta(dcb)-h_\delta(cba)
&=-h_\delta(bcd)+h_\delta(abc)\\
&=h_\delta(abc)-h_\delta(bcd),
\end{align*}
so $G_{dcba}(\delta)=G_{abcd}(\delta)$ identically.
\end{itemize}
The $65$ nonbinary four-letter words therefore pair into exactly $35$
symmetric classes ($5$ palindromes and $30$ reversal pairs).

\begin{theorem}[All-noise multiplicative NAND contraction]
\label{thm:nand-certificate}
With $W_\delta$ from \eqref{eq:nand-potential}--\eqref{eq:W1-def} and
$h_\delta$ from \eqref{eq:nand-coboundary}, every word $abcd\in\Y^4$ admits
the exact unnormalized degree-seven Bernstein expansion ($t=2\delta$)
\begin{equation}
32\,G_{abcd}(t/2)
=\sum_{m=0}^7 N_m(abcd)\,t^m(1-t)^{7-m},
\label{eq:nand-integer-bernstein}
\end{equation}
where every coefficient $N_m(abcd)$ is a nonnegative integer. The $35$
nonbinary symmetric rows are printed in full in
Table~\ref{tab:nand-integer-certificate} of
Appendix~\ref{app:nand-certificate}. Consequently, for every
$\delta\in[0,1/2]$,
\begin{equation}
\mathcal C_\delta W_\delta
\cycleq (1-\delta^2)\,W_\delta,
\qquad
2\{u\}\cycleq W_\delta\cycleq 6\{u\}.
\label{eq:nand-certified}
\end{equation}
\end{theorem}

\begin{proof}
Expanding $G_{abcd}(t/2)$ from \eqref{eq:nand-local-kernel},
\eqref{eq:C3-entry}, \eqref{eq:W0-def}--\eqref{eq:W1-def}, and
\eqref{eq:nand-coboundary} and expressing each degree-seven polynomial in the
basis $\{t^m(1-t)^{7-m}\}_{m=0}^7$ yields the exact integer values
$N_m(abcd)\geq0$ in Table~\ref{tab:nand-integer-certificate} for all $35$
symmetric nonbinary classes (and $N_m(abcd)=0$ for all $16$ binary words).
Because $t^m(1-t)^{7-m}\geq0$ on $t\in[0,1]$, it follows that
$G_{abcd}(\delta)\geq0$ for every $abcd\in\Y^4$ and every $\delta\in[0,1/2]$.

Now let $y=y_0\cdots y_{n-1}$ be any cyclic word of length $n\geq4$ (indices
modulo $n$), and put $v_i=y_iy_{i+1}y_{i+2}y_{i+3}$ and
$s_i=y_iy_{i+1}y_{i+2}$. Summing $G_{v_i}(\delta)\geq0$ over
$0\leq i\leq n-1$, both the symmetric averaging
$\frac12\sum_i(W_\delta(s_i)+W_\delta(s_{i+1}))=W_\delta[y]$ and the
coboundary telescoping $\sum_i(h_\delta(s_i)-h_\delta(s_{i+1}))=0$ hold
identically under the cyclic shift $i\mapsto i+1$. Hence
\[
0\leq\sum_{i=0}^{n-1}G_{v_i}(\delta)
=(1-\delta^2)W_\delta[y]-(\mathcal C_\delta W_\delta)[y],
\]
proving $\mathcal C_\delta W_\delta\cycleq(1-\delta^2)W_\delta$. The
two-sided bounds in \eqref{eq:nand-certified} are Lemma~\ref{lem:nand-domination}.
\end{proof}

\subsection{Construction of the potential and coboundary}
\label{subsec:nand-discovery}

The potential $W_\delta$ and coboundary $h_\delta$ are constructed by combining
the structural constraints of Theorem~\ref{thm:rank-minimality} with linear
programming and gauge reduction:
\begin{itemize}
\item \emph{Choice of linear degree.} Part~3 of Theorem~\ref{thm:rank-minimality}
rules out degree-zero rank-three potentials near $\delta=0$, so linear
dependence $W_\delta=(1-2\delta)W_0+2\delta W_1$ is the lowest admissible
polynomial degree and keeps each local residual $G_{abcd}$ at degree seven.
\item \emph{Choice of multiplicative target $1-\delta^2$.}
Part~4 of Theorem~\ref{thm:rank-minimality} shows that uniformly bounded rank-three
families cannot exceed $O(\delta^2)$ coercive drift, and small-$\delta$ linear
programs confirmed a quadratic ceiling. Prescribing the direct multiplicative
target $\mathcal C_\delta W_\delta\cycleq(1-\delta^2)W_\delta$ unifies drift
and domination into a single inequality that stays strictly contractive up to
$\delta=1/2$.
\item \emph{Cutting-plane search and gauge reduction.} Candidate weights were
first sought by a cutting-plane linear program over the $27$-vertex, $81$-edge
ternary de Bruijn graph, using exact Bellman--Ford separation to find negative
cycles. Enforcing left--right symmetry $W_\delta(cba)=W_\delta(abc)$ and
fixing the two-dimensional symmetric coboundary gauge (via
$W_\delta(00u)=W_\delta(u0u)=0$) revealed that only five pattern groups carry
active weight, allowing rational rounding to the integer controls in
$\{0,1,2,3\}$ of \eqref{eq:W0-def}--\eqref{eq:W1-def} with immediate bounds
$2N\leq W_\delta\leq 6N$.
\item \emph{Compact coboundary.} Left--right symmetry of $W_\delta$
forces any symmetric local certificate~\eqref{eq:G-abcd} to use an
anti-symmetric coboundary ($h_\delta(cba)=-h_\delta(abc)$), immediately
eliminating all nine palindromes and leaving only seven $u$-containing reversal
pairs. Minimizing the $\ell_1$ norm of degree-two Bernstein coboundary controls
over those seven pairs zeroed out the $1uu$ pair and rounded the remaining six
pairs to multiples of $1/4$ (eight nonzero Bernstein entries in total), making
$32\,G_{abcd}(t/2)$ an integer polynomial with nonnegative Bernstein
coefficients.
\end{itemize}
Once $(W_\delta,h_\delta)$ is fixed, Theorem~\ref{thm:nand-certificate}
follows directly from the $35\times8=280$ exact nonnegative integer Bernstein
coefficients printed in Appendix~\ref{app:nand-certificate}, which can be
verified directly in exact rational arithmetic.

\subsection{Three-site boundary admissibility and sequential coupling}

Theorem~\ref{thm:nand-certificate} establishes contraction on cyclic
(wrap-around) words, whereas the noisy grid evolves on finite expanding
rows with two one-parent boundaries. To transfer this contraction to finite
rows, we wait until three sites at each end of the row have coupled to binary
symbols, after which all wrapping windows vanish and both boundaries remain
binary forever.

Call a ternary row $y=y_0\cdots y_k\in\Y^{k+1}$ \emph{admissible} when
$k\geq5$ (so the row has length at least six) and its first three and last
three symbols are binary:
\[
y_0,y_1,y_2,\ y_{k-2},y_{k-1},y_k\in\{0,1\}.
\]
Three binary boundary symbols on each side suffice for exact cyclic-to-grid
transfer of a rank-three $u$-only form (two binary symbols per side leave the
wrapping length-four window $y_k y_0 y_1 y_2$ of $\mathcal C_\delta w$
nonbinary).

\begin{lemma}[Admissible-row transfer]
\label{lem:nand-admissible-transfer}
Let $y=y_0\cdots y_k\in\Y^{k+1}$ be admissible ($k\geq5$), and let $w$ be a
$u$-only form of rank at most three. Then $w(y)=w[y]$, the output row
$Y_{k+1}$ is deterministically admissible, and
\begin{equation}
\E[w(Y_{k+1})\mid Y_k=y]=(\mathcal C_\delta w)[y].
\label{eq:admissible-expectation-identity}
\end{equation}
In particular, for $W_\delta$ and every $\delta\in[0,1/2]$,
\begin{equation}
\E[W_\delta(Y_{k+1})\mid Y_k=y]
\leq (1-\delta^2)\,W_\delta(y).
\label{eq:ordinary-admissible-drift}
\end{equation}
\end{lemma}

\begin{proof}
Any wrapping window of length at most three in $y$ (namely $y_ky_0$,
$y_{k-1}y_ky_0$, or $y_ky_0y_1$) consists solely of binary symbols, so it
contributes zero to the $u$-only form $w$, giving $w(y)=w[y]$. Similarly,
$\mathcal C_\delta w$ is a $u$-only rank-four form: a binary parent word in
$\{0,1\}^4$ produces only shared binary children under
\eqref{eq:nand-local-kernel}, on which $w$ vanishes. The three wrapping
length-four windows of $y$ (namely $y_{k-2}y_{k-1}y_ky_0$,
$y_{k-1}y_ky_0y_1$, and $y_ky_0y_1y_2$) also consist solely of binary symbols,
so the cyclic and ordinary evaluations of $\mathcal C_\delta w$ on $y$ agree.

In the output row $Y_{k+1}$ (indices $0,\ldots,k+1$), site $0$ depends only on
$y_0\in\{0,1\}$, site $1$ depends on $(y_0,y_1)\in\{0,1\}^2$, and site $2$
depends on $(y_1,y_2)\in\{0,1\}^2$. By the same argument on the right, sites
$k-1,k,k+1$ depend only on the binary symbols $y_{k-2},y_{k-1},y_k$. Under
\eqref{eq:ternary-bsc} and \eqref{eq:nand-local-kernel}, binary parents yield
binary children deterministically, so $Y_{k+1}$ is admissible. Consequently,
the first ordinary output triple $(Y_{k+1,0},Y_{k+1,1},Y_{k+1,2})$ and the
last ordinary output triple $(Y_{k+1,k-1},Y_{k+1,k},Y_{k+1,k+1})$ are binary
and contribute zero to $w(Y_{k+1})$. Each remaining ordinary output triple,
starting at $j\in\{1,\ldots,k-2\}$, has the unique interior parent window
$y_{j-1}y_jy_{j+1}y_{j+2}$, ranging over all $k-2$ nonwrapping length-four
windows of $y$. Applying \eqref{eq:nand-window-transition} and linearity of
expectation gives $\E[w(Y_{k+1})\mid Y_k=y]=(\mathcal C_\delta w)(y)=(\mathcal C_\delta w)[y]$.

Finally, applying Theorem~\ref{thm:nand-certificate} to $w=W_\delta$ yields
$\E[W_\delta(Y_{k+1})\mid Y_k=y]=(\mathcal C_\delta W_\delta)[y]\leq(1-\delta^2)W_\delta[y]=(1-\delta^2)W_\delta(y)$,
proving \eqref{eq:ordinary-admissible-drift}.
\end{proof}

Instead of waiting for all boundary sites to reset in a single row, track the
binary boundary prefixes sequentially. For $k\geq2$, define
\begin{align*}
L_k&:=\max\{\ell\in\{0,1,2,3\}:Y_{k,0},\ldots,Y_{k,\ell-1}\in\{0,1\}\},\\
R_k&:=\max\{\ell\in\{0,1,2,3\}:Y_{k,k-\ell+1},\ldots,Y_{k,k}\in\{0,1\}\},
\end{align*}
with the empty prefix corresponding to $\ell=0$, and define the admissibility
time
\begin{equation}
T:=\inf\{k\geq5:L_k=3\text{ and }R_k=3\}.
\label{eq:nand-burn-in}
\end{equation}

\begin{lemma}[Sequential three-stage boundary coupling]
\label{lem:nand-burn-in}
For every $\delta\in(0,1/2)$ and every $k\geq5$,
\begin{equation}
\begin{aligned}
\Prob(T>k)
&\leq 2\sum_{i=0}^2\binom{k-2}{i}(2\delta)^i(1-2\delta)^{k-2-i}\\
&\leq k^2(1-2\delta)^{k-4}.
\end{aligned}
\label{eq:burn-in-tail}
\end{equation}
Once $T$ occurs, admissibility persists for all later depths.
\end{lemma}

\begin{proof}
Forward invariance of $L_k\geq\ell$ (and $R_k\geq\ell$) holds deterministically
for every $\ell\in\{0,1,2,3\}$: if $Y_{k,0},\ldots,Y_{k,\ell-1}\in\{0,1\}$,
then every parent of $Y_{k+1,0},\ldots,Y_{k+1,\ell-1}$ is binary, so those
$\ell$ output sites remain binary. Hence $L_{k+1}\geq L_k$ and
$R_{k+1}\geq R_k$ deterministically for all $k\geq2$. In particular,
admissibility persists forever once reached.

Now fix $k\geq2$ and suppose $L_k=\ell\in\{0,1,2\}$. Because $L_{k+1}\geq\ell$
deterministically, $L_{k+1}\geq\ell+1$ whenever $Y_{k+1,\ell}\in\{0,1\}$.
If $\ell=0$, site $0$ uses \eqref{eq:ternary-bsc} and becomes binary with
probability at least $2\delta$. If $\ell\in\{1,2\}$, then since $k\geq2$ site
$\ell$ is an interior vertex of row $k+1$ (as $1\leq\ell\leq2\leq k$), so
\eqref{eq:nand-binary-floor} gives
$\Prob(Y_{k+1,\ell}\in\{0,1\}\mid Y_k)\geq2\delta$. Thus on $\{L_k=\ell\}$
for $\ell\in\{0,1,2\}$,
\[
\Prob(L_{k+1}=\ell\mid\mathcal F_k)\leq 1-2\delta,
\]
where $\mathcal F_k=\sigma(Y_0,\ldots,Y_k)$.

Because $L_k$ is nondecreasing and advances by at least one with conditional
probability at least $2\delta$ whenever $L_k<3$, coupling $(L_k)_{k\geq2}$ with
i.i.d.\ $\Ber(2\delta)$ indicators $(I_m)_{m\geq3}$ yields
$L_k\geq\min\{3,\sum_{m=3}^k I_m\}$ for all $k\geq2$. Hence
\begin{align*}
\Prob(L_k<3)
&\leq\Prob\!\left(\sum_{m=3}^k I_m\leq2\right)\\
&=\sum_{i=0}^2\binom{k-2}{i}(2\delta)^i(1-2\delta)^{k-2-i}.
\end{align*}
By identical reasoning on the right boundary, $\Prob(R_k<3)$ obeys the same
bound. For $k\geq5$, $\{T>k\}=\{L_k<3\}\cup\{R_k<3\}$ by monotonicity of
$L_k,R_k$, so a union bound gives the first inequality in
\eqref{eq:burn-in-tail}. Since $2\delta<1$ and $1-2\delta<1$, every term
satisfies $(2\delta)^i(1-2\delta)^{k-2-i}\leq(1-2\delta)^{k-4}$ for
$i\in\{0,1,2\}$, and
\[
2\left(1+(k-2)+\binom{k-2}{2}\right)=k^2-3k+4<k^2
\qquad(k\geq5),
\]
proving the second inequality in \eqref{eq:burn-in-tail}.
\end{proof}

\subsection{Explicit quadratic-rate exponential decay}

Combining Lemma~\ref{lem:nand-domination},
Lemma~\ref{lem:nand-admissible-transfer}, and Lemma~\ref{lem:nand-burn-in}
gives a closed-form exponential decay bound at rate $1-\delta^2$ across the
entire interval $(0,1/2)$.

\begin{theorem}[Exponential NAND and NOR decay]
\label{thm:nand-exponential}
For every fixed $\delta\in(0,1/2)$, set
$q_\delta:=1-\delta^2$ and
$\theta_\delta:=(1-2\delta)/(1-\delta^2)\in(0,1)$. Then common NAND and common
NOR satisfy
\begin{equation}
\Delta_k
\leq C_\delta\left(1-\delta^2\right)^k
\qquad\text{for all }k\geq0,
\label{eq:nand-final-rate}
\end{equation}
with the explicit finite constant
\begin{equation}
C_\delta
:=\frac{16\,q_\delta^{-4}}{(1-\theta_\delta)^3}
 +\frac{288\,q_\delta^{-5}}{(1-\theta_\delta)^4}.
\label{eq:nand-explicit-C}
\end{equation}
\end{theorem}

\begin{proof}
Observe first that on $(0,1/2)$ one has $\delta^2<\frac12\delta<2\delta$, so
$0<1-2\delta<q_\delta<1$ and hence $\theta_\delta\in(0,1)$.

For $0\leq k\leq4$, $C_\delta>q_\delta^{-4}$, so
$C_\delta q_\delta^k>q_\delta^{k-4}\geq1\geq\Delta_k$.

Now fix $k\geq5$. Conditionally on $\{T=m\}$ for $5\leq m\leq k$, the event
$\{T=m\}$ is $\mathcal F_m$-measurable and all transitions after depth $m$ use
fresh independent edge noise, so iterating \eqref{eq:ordinary-admissible-drift}
gives $\E[W_\delta(Y_k)\mid T=m]\leq q_\delta^{k-m}\E[W_\delta(Y_m)\mid T=m]$.
Since row $m$ has $m+1$ sites, Lemma~\ref{lem:nand-domination} yields
$W_\delta(Y_m)\leq 6N(Y_m)\leq 6(m+1)$ and
$\one_{\{N_k>0\}}\leq N_k\leq\frac12 W_\delta(Y_k)$. Markov's inequality then
gives
\begin{equation}
\Prob(N_k>0\mid T=m)
\leq 3(m+1)q_\delta^{k-m}.
\label{eq:conditional-nand-tail}
\end{equation}
Moreover, for every $m\geq5$,
\begin{equation}
\Prob(T=m)\leq (m-1)^2(1-2\delta)^{m-5}:
\label{eq:T-point-bound}
\end{equation}
at $m=5$ the right-hand side equals $16\geq1\geq\Prob(T=5)$, while for
$m\geq6$ Lemma~\ref{lem:nand-burn-in} at depth $m-1\geq5$ gives
$\Prob(T=m)\leq\Prob(T>m-1)\leq(m-1)^2(1-2\delta)^{m-5}$.

Splitting $\Prob(N_k>0)$ according to $T$ and substituting
\eqref{eq:burn-in-tail}, \eqref{eq:conditional-nand-tail}, and
\eqref{eq:T-point-bound} yields
\begin{align*}
\Delta_k
&\leq\Prob(N_k>0)\\
&\leq\Prob(T>k)
 +\sum_{m=5}^k\Prob(N_k>0\mid T=m)\Prob(T=m)\\
&\leq k^2(1-2\delta)^{k-4}\\
&\quad+3\sum_{m=5}^k(m+1)(m-1)^2q_\delta^{k-m}(1-2\delta)^{m-5}\\
&=q_\delta^k\Biggl[
 q_\delta^{-4}k^2\theta_\delta^{k-4}\\
&\qquad\quad+3\,q_\delta^{-5}\sum_{j=0}^{k-5}(j+6)(j+4)^2\theta_\delta^j
\Biggr],
\end{align*}
where $j=m-5$. For every integer $j\geq0$, elementary comparison gives
$(j+4)^2\leq16\binom{j+2}{2}$ and
$(j+6)(j+4)^2\leq96\binom{j+3}{3}$. Using the binomial series
$\sum_{j=0}^\infty\binom{j+d}{d}\theta^j=(1-\theta)^{-(d+1)}$ for
$\theta\in(0,1)$ therefore gives
\[
k^2\theta_\delta^{k-4}
\leq\sum_{j=0}^\infty(j+4)^2\theta_\delta^j
\leq\frac{16}{(1-\theta_\delta)^3}
\]
and
\[
\sum_{j=0}^{k-5}(j+6)(j+4)^2\theta_\delta^j
\leq\frac{96}{(1-\theta_\delta)^4}.
\]
Substituting $3\cdot 96=288$ establishes \eqref{eq:nand-final-rate} with the
constant \eqref{eq:nand-explicit-C}. Global bit complementation transfers the
identical bound to common NOR.
\end{proof}

The contraction factor $q_\delta=1-\delta^2$ is strictly decreasing in $\delta$
and remains bounded away from one even as $\delta\uparrow1/2$.

\subsection{Structural sharpness and rank obstructions}

The explicit family $W_\delta$ is minimal in rank, minimal in polynomial
degree, and order-optimal in coercive-drift scaling within the class of
uniformly bounded rank-three $u$-only potentials of
Proposition~\ref{prop:mmp-nand}. Proposition~\ref{prop:rank-obstruction} below
states Theorem~\ref{thm:rank-minimality} precisely in the cyclic-potential
notation of this section.

\begin{proposition}[Structural sharpness and rank obstructions]
\label{prop:rank-obstruction}
Consider the $u$-only cyclic-potential inequalities \eqref{eq:mmp-criterion}
with any $C(\delta)>0$:
\begin{enumerate}
\item A rank-one potential exists if and only if
$\delta\in\bigl[\frac{3-\sqrt{5}}{4},\frac12\bigr)$.
\item No rank-two potential exists for any $\delta\in(0,1/9]$, whereas a
rank-two potential exists at $\delta=1/8$ (bracketing the rank-two transition
inside $(1/9,1/8]$).
\item No $\delta$-independent (degree-zero) rank-three $u$-only potential
satisfies \eqref{eq:mmp-criterion} on any open interval $(0,\epsilon)$.
\item There is an explicit seven-word nonnegative cycle combination
$\mu_\delta=\alpha+\delta\beta$ with $\{u\}[\alpha]=6$ such that both the
$\delta^0$ and $\delta^1$ coefficients of
$(w-\mathcal C_\delta w)[\mu_\delta]$ vanish identically for every rank-three
$u$-only form $w$. Consequently, no uniformly bounded rank-three $u$-only
family with $w_\delta\cycgeq\{u\}$ achieves coercive drift
$w_\delta-\mathcal C_\delta w_\delta\cycgeq c(\delta)\{u\}$ with
$c(\delta)/\delta^2\to\infty$ as $\delta\downarrow0$.
\end{enumerate}
\end{proposition}

\begin{proof}
All four parts are proved directly in Appendix~\ref{app:rank-minimality} from
explicit cyclic-word evaluations and coboundaries, with no coboundary-necessity,
normalization, or symmetry assumptions. Part~(1) tests the cyclic word $1u$
and exhibits a one-line coboundary for $w=\{u\}$. Part~(2) applies an exact
polynomial identity to $01u1$, $101uu$, $01uu$, $10uu$, and $uuu$ on $[0,1/9]$,
plus an explicit rank-two potential at $\delta=1/8$. Part~(3) uses an exact
nine-word integer identity built on the noiseless period-two orbit
$00uuu\leftrightarrow 11uu1$. Part~(4) verifies the exact vanishing of the
$\delta^0$ and $\delta^1$ terms on $\mu_\delta=\alpha+\delta\beta$ across all
nineteen rank-three $u$-only basis words.
\end{proof}

At $\delta=0$, the rank-two failure has a one-line dynamical explanation:
noiseless NAND maps the four-periodic pattern $01u1$ to $1uu1$, which
preserves every $\{1u\}$ and $\{u1\}$ occurrence while creating a $\{uu\}$
pair, giving $w[01u1]-(\mathcal C_0w)[01u1]=-\alpha_{uu}\leq -C<0$. At rank
three, the period-two orbit $00uuu\leftrightarrow 11uu1$ similarly forces
first-order $\delta$-dependence (Part~(3)) and, together with the fixed pattern
$u\mapsto u$, cancels first-order dissipation (Part~(4)). The scope of
Proposition~\ref{prop:rank-obstruction} applies to the class of $u$-only cyclic
potentials in Proposition~\ref{prop:mmp-nand}. Higher-rank energies, different
couplings, and noncyclic Lyapunov methods remain outside these bounds.
% === END sections/05_nand.tex ===
% === BEGIN sections/06_completion_discussion.tex ===
\section{Conclusion and Structural Picture}
\label{sec:completion}

\begin{table*}[!t]
\centering
\small
\caption{Phase geometry and the corresponding contraction mechanism.}
\label{tab:phase-mechanisms}
\begin{tabular}{lllll}
\toprule
Class & Phase & Tracked structure & Dissipative description & Rate\\
\midrule
AND/OR & homogeneous & disagreement path & oriented percolation & qualitative \cite{MakurMosselPolyanskiy2022}\\
Implication & spatial & oriented interface & weighted path metric & $O((1-2\delta^2)^k)$\\
NAND/NOR & temporal & unresolved local pattern & linear energy modulo coboundary & $O((1-\delta^2)^k)$\\
\bottomrule
\end{tabular}
\end{table*}

We now assemble the results of Sections~\ref{sec:reductions}--\ref{sec:nand} to
prove Theorems~\ref{thm:main}--\ref{thm:rank-minimality}. The three nonlinear
classes and their contraction mechanisms are summarized in
Table~\ref{tab:phase-mechanisms}.

\begin{proof}[Proof of Theorem~\ref{thm:main}]
Write
\[
f(x,y)=a\oplus bx\oplus cy\oplus dxy.
\]
If $d=0$, then $f$ is affine. According to the Hamming weight of $(b,c)$, it
is constant, essentially unary, or parity-like. The first two cases are
Lemmas~\ref{lem:constant} and~\ref{lem:unary}. The parity case is
\cite[Theorem~2]{MakurMosselPolyanskiy2022}, together with global
complementation.

Suppose $d=1$. Proposition~\ref{prop:boolean-structure} writes $f$ as an AND
gate with input and output complements, and
Proposition~\ref{prop:phase-normal-forms} shows that these complements form
one of three compatible media. The homogeneous phase is common AND or OR and
follows from \cite[Theorem~1]{MakurMosselPolyanskiy2022} together with global
complementation. The spatial phase is the implication orbit and follows from
Theorem~\ref{thm:implication}. The temporal phase is the NAND/NOR orbit and
follows from Theorem~\ref{thm:nand-exponential}. Reflection and global
complementation preserve complete-row total variation, so these
representatives cover all sixteen common binary rules.
\end{proof}

Theorems~\ref{thm:implication} and~\ref{thm:nand-exponential} prove
Theorem~\ref{thm:new-exponential}, and Proposition~\ref{prop:rank-obstruction}
together with Theorem~\ref{thm:nand-certificate} proves
Theorem~\ref{thm:rank-minimality}.

\subsection{From algebra to dynamics}

The algebraic normal form separates two fundamentally different ways of
propagating a bit. Affine gates preserve superposition: constants erase the
interior, unary gates select paths, and parity combines paths linearly. Nonlinear
gates are canalizing. Three input corners give one background value, and only
one corner sustains the opposite value. After a gauge change, this is the
absorbing behavior of AND or OR.

The remaining distinction is the geometry of the gauge: constant (homogeneous
phase), site-dependent (spatial phase), or row-dependent (temporal phase). This
geometry determines which local structure must be tracked to prove contraction.

Tracking bare disagreements (as in oriented percolation for AND) is too coarse
for the two nonhomogeneous phases. In the spatial phase, each disagreement
carries a persistent left--right interface orientation that governs its future
branching. In the temporal phase, that orientation flips at every row, so
contraction must instead track short local patterns (length-three words).

\subsection{Dissipation modulo transport}

Returning to the transport-versus-dissipation viewpoint introduced in
Section~\ref{sec:introduction}, canalization permits uncertainty to move before
it disappears, so local contributions need not decrease at the same site. The
common principle across all three nonlinear phases is to measure unresolved
information after accounting for local transport between adjacent sites.
For AND, that transport is already represented by open oriented paths, and the
percolation argument of \cite{MakurMosselPolyanskiy2022} supplies decay. For implication, the spatial
gauge directly produces the spatially alternating OR/AND medium in which the two
interface orientations have different propagation behavior. Assigning them
different future costs turns branching at a forward interface and absorption
at a reverse interface into one strict path-metric contraction.

For NAND, the temporal gauge shows why no single-row interface orientation can
persist, motivating a return to time-homogeneous native NAND coordinates where
transport occurs between overlapping words. With symmetric averaging and
multiplicative contraction target $(1-\delta^2)$, the local certificate has the
form
\begin{equation}
\begin{aligned}
&\frac{1-\delta^2}{2}\bigl(W_\delta(abc)+W_\delta(bcd)\bigr)\\
&\qquad-(\mathcal C_\delta W_\delta)(abcd)
 +h_\delta(abc)-h_\delta(bcd)\geq0.
\end{aligned}
\label{eq:structural-coboundary}
\end{equation}
The coboundary difference $h_\delta(abc)-h_\delta(bcd)$ telescopes to zero
around every cyclic word, reassigning local energy while preserving its
cyclic total. This is the pattern analogue of orienting the implication metric:
a local increase caused by transport is offset by the coboundary shift.

Theorem~\ref{thm:rank-minimality} locates the exact structural boundaries of
this mechanism. At high noise ($\delta\geq\frac{3-\sqrt{5}}{4}$), bare
one-site dissipation $\{u\}$ already overcomes worst-case propagation along
$1u$. At intermediate noise (by $\delta=1/8$), pair energies suffice. In the
low-noise regime $(0,1/9]$, however, the pattern $01u1\mapsto 1uu1$ creates
unresolved pairs without changing length-two boundary counts, forcing a
length-three energy that sees both sides of an unresolved symbol
simultaneously. At rank three, the period-two orbit
$00uuu\leftrightarrow 11uu1$ forces any valid all-noise energy to vary with
$\delta$ (making linear dependence minimal) and, together with the fixed
pattern $u\mapsto u$, cancels first-order drift along a seven-word cycle
combination (making $\Theta(\delta^2)$ coercive drift sharp for bounded
rank-three families).

\subsection{Boundary regeneration}

The interior descriptions are translation-invariant, whereas each finite row has
two one-parent boundary sites. Both new proofs isolate this mismatch as a
finite boundary effect controlled by canalization and positive noise. For implication,
canalization at the adjacent interior boundary gate raises the two-bit reset
probability to $4\delta^2$, matching the $\Omega(\delta^2)$ interior margin. For
NAND, three binary symbols at each end suffice for
cyclic-to-grid transfer, and tracking the maximal binary prefix and suffix
sequentially yields an $O(k^2(1-2\delta)^k)$ boundary-coupling tail that strictly
outpaces the interior contraction $1-\delta^2$ across the entire noise interval.

This separation is useful beyond the present model. Whenever a local contraction
inequality holds away from finitely many moving boundary coordinates, sequential
boundary regeneration avoids forcing a single translation-invariant functional
to absorb boundary effects and avoids losing high-order simultaneous-reset
exponents.

\subsection{Further questions}

The theorem resolves the common-gate problem with explicit $\Omega(\delta^2)$
decay ($1-2\delta^2$ for implication and $1-\delta^2$ for NAND/NOR) across
$0<\delta<1/2$, and establishes that rank three, degree one, and
$O(\delta^2)$ drift scaling are all sharp for uniformly bounded $u$-only NAND
potentials.

Three natural questions remain open. First, while both
nonhomogeneous proofs achieve $\Omega(\delta^2)$ exponents that stay bounded
away from zero as $\delta\uparrow1/2$, determining the true small-noise
scaling of the complete-row total-variation exponent (linear versus quadratic
in $\delta$) remains open for both implication and NAND. By
Part~4 of Theorem~\ref{thm:rank-minimality}, achieving linear-in-$\delta$ decay for
NAND would require going beyond uniformly bounded rank-three $u$-only
potentials.

Second, allowing different deterministic gates at different vertices is a
strictly stronger problem. The global phase gauges used here rely on one
common gate. Varying gates across vertices can create incompatible spatial and
temporal phases or hierarchical error-correcting behavior. Reliable noisy
computation is possible in less geometrically constrained circuit models
\cite{vonNeumann1956,EvansSchulman1999,Unger2008}, so any extension to
vertex-varying gates requires a genuinely new mechanism.

Third, extending the classification to higher-dimensional directed grids
($d\geq3$) introduces qualitatively new behavior. In dimension $d\geq3$,
interior vertices have in-degree $d$ and each layer is a $(d-1)$-dimensional
lattice, where noisy cellular automata such as two-dimensional majority-type
rules can preserve information at small positive noise. Determining which
common $d$-input Boolean gates satisfy all-noise non-reconstruction versus
admitting a nontrivial phase transition in dimension $d\geq3$ remains open.
% === END sections/06_completion_discussion.tex ===

\ifdefined\twocolumnedition
\clearpage
\onecolumn
\fi
\appendices
% === BEGIN appendices/A_implication_certificate.tex ===
\section{Implication Margin Formulas}
\label{app:imp-certificate}

The local formulas in Lemma~\ref{lem:imp-local} are as follows. Put
$t=2\delta$ and
$B_j^d(t)=\binom dj t^j(1-t)^{d-j}$. The nine margin polynomials and their
Bernstein coefficient lists are shown in Table~\ref{tab:imp-slacks}. A list
$(b_0,\ldots,b_d)$ means
\[
S_m(t/2)=\sum_{j=0}^d b_jB_j^d(t).
\]

\begin{table}[ht]
\centering
\caption{Implication margin polynomials.}
\label{tab:imp-slacks}
\renewcommand{\arraystretch}{1.25}
\begin{tabular}{c>{\raggedright\arraybackslash}p{0.43\linewidth}>{\raggedright\arraybackslash}p{0.37\linewidth}}
\toprule
$m$ & $S_m(\delta)$ & Bernstein coefficients \\
\midrule
1 & $15\delta^2-19\delta^3+32\delta^4-12\delta^5$
  & $(0,0,3/8,71/80,17/10,3)$ \\
2 & $2\delta+2\delta^2+12\delta^3$
  & $(0,1/3,5/6,3)$ \\
3 & $2\delta+19\delta^2-31\delta^3+32\delta^4-12\delta^5$
  & $(0,1/5,7/8,131/80,5/2,7/2)$ \\
4 & $4\delta-11\delta^2+43\delta^3-32\delta^4+12\delta^5$
  & $(0,2/5,21/40,73/80,17/10,3)$ \\
5 & $4\delta+6\delta^2$
  & $(0,1,7/2)$ \\
6 & $4\delta+23\delta^2-43\delta^3+32\delta^4-12\delta^5$
  & $(0,2/5,11/8,191/80,33/10,4)$ \\
7 & $6\delta-7\delta^2+31\delta^3-32\delta^4+12\delta^5$
  & $(0,3/5,41/40,133/80,5/2,7/2)$ \\
8 & $6\delta+10\delta^2-12\delta^3$
  & $(0,1,17/6,4)$ \\
9 & $8\delta-3\delta^2+19\delta^3-32\delta^4+12\delta^5$
  & $(0,4/5,61/40,193/80,33/10,4)$ \\
\bottomrule
\end{tabular}
\end{table}

Compare each row with the degree-$d_m$ Bernstein expansion of $2t^2$:
$(0,0,2)$ for $d=2$, $(0,0,2/3,2)$ for $d=3$, and
$(0,0,1/5,3/5,6/5,2)$ for $d=5$. Every printed coefficient $b_{m,j}$ dominates
the corresponding entry of $2t^2$, proving
$S_m(\delta)\geq2(2\delta)^2=8\delta^2>0$ for all $\delta\in(0,1/2)$.

The neighborhood word in Table~\ref{tab:imp-contexts} is
$x_{i-2}^-x_{i-1}^-x_{i+1}^-x_{i+2}^-$, and the table entry is the index $m$
of the margin in Table~\ref{tab:imp-slacks}.

\begin{table}[ht]
\centering
\caption{Assignment of local implication neighborhoods to margin forms.}
\label{tab:imp-contexts}
\setlength{\tabcolsep}{3.5pt}
\begin{tabular}{c|rrrrrrrr}
\toprule
$p$ & $0000$&$0001$&$0010$&$0011$&$0100$&$0101$&$0110$&$0111$\\
\midrule
$0$&3&5&6&8&1&2&3&5\\
$1$&7&5&4&2&9&8&7&5\\
\bottomrule
\end{tabular}

\vspace{1ex}

\begin{tabular}{c|rrrrrrrr}
\toprule
$p$ & $1000$&$1001$&$1010$&$1011$&$1100$&$1101$&$1110$&$1111$\\
\midrule
$0$&5&7&8&9&2&4&5&7\\
$1$&5&3&2&1&8&6&5&3\\
\bottomrule
\end{tabular}
\end{table}

The table groups neighborhoods that produce the same drift polynomial after
substituting the four child laws. The Bernstein domination therefore proves
$s_\delta^{\mathrm{loc}}\geq8\delta^2$ across the entire open noise interval.
% === END appendices/A_implication_certificate.tex ===
% === BEGIN appendices/B_nand_certificate.tex ===
\section{Complete Linear Integer NAND Certificate}
\label{app:nand-certificate}

This appendix prints the complete all-noise NAND certificate of
Theorem~\ref{thm:nand-certificate}: the integer controls of $W_\delta$, the
quadratic coboundary $h_\delta$, and all $35\times8=280$ nonnegative integers
$N_m(abcd)$ in \eqref{eq:nand-integer-bernstein}.

\subsection{Integer potential controls and quadratic coboundary}

Table~\ref{tab:nand-controls} lists the integer values $W_0(abc)$ and
$W_1(abc)$ from \eqref{eq:W0-def}--\eqref{eq:W1-def} on all twelve symmetric
$u$-containing length-three orbits. Binary words in $\{0,1\}^3$ have weight
zero identically.

\begin{table}[ht]
\centering
\caption{Integer controls for the symmetric linear NAND energy
$W_\delta=(1-2\delta)W_0+2\delta W_1$.}
\label{tab:nand-controls}
\begin{tabular}{c|rr||c|rr}
\toprule
Orbit $\{v,\operatorname{rev}(v)\}$&$W_0$&$W_1$&Orbit $\{v,\operatorname{rev}(v)\}$&$W_0$&$W_1$\\
\midrule
$00u,\,u00$&$0$&$0$&$11u,\,u11$&$1$&$2$\\
$01u,\,u10$&$2$&$0$&$1u1$&$2$&$2$\\
$0u0$&$2$&$3$&$1uu,\,uu1$&$2$&$2$\\
$0u1,\,1u0$&$2$&$2$&$u0u$&$0$&$0$\\
$0uu,\,uu0$&$2$&$2$&$u1u$&$2$&$0$\\
$10u,\,u01$&$0$&$1$&$uuu$&$2$&$2$\\
\bottomrule
\end{tabular}
\end{table}

Table~\ref{tab:nand-coboundary} lists the six nonzero anti-symmetric pairs of
the quadratic coboundary $h_\delta$ from \eqref{eq:nand-coboundary}, in both
degree-two Bernstein form ($t=2\delta$) and monomial $\delta$-form. For each
listed word $v$, $h_\delta(\operatorname{rev}(v))=-h_\delta(v)$. All unlisted
words (palindromes, $1uu$, $uu1$, and binary words) have $h_\delta\equiv0$.

\begin{table}[ht]
\centering
\caption{Nonzero pairs of the anti-symmetric quadratic coboundary $h_\delta$.}
\label{tab:nand-coboundary}
\begin{tabular}{c|rrr|l}
\toprule
$v$&$h_0$&$h_1$&$h_2$&$h_\delta(v)$\\
\midrule
$00u$&$0$&$-1/4$&$-3/4$&$-\delta-\delta^2$\\
$01u$&$0$&$-1/4$&$0$&$-\delta+2\delta^2$\\
$0u1$&$0$&$-1/4$&$0$&$-\delta+2\delta^2$\\
$0uu$&$0$&$-1/2$&$0$&$-2\delta+4\delta^2$\\
$10u$&$0$&$-1/4$&$0$&$-\delta+2\delta^2$\\
$11u$&$1/2$&$-1/4$&$0$&$\tfrac12-3\delta+4\delta^2$\\
\bottomrule
\end{tabular}
\end{table}

\subsection{Complete 35-row nonnegative integer certificate}

For every $abcd\in\Y^4$, recall the degree-seven local contraction polynomial
$G_{abcd}(\delta)$ from \eqref{eq:G-abcd} and its scaled unnormalized
Bernstein expansion
\[
32\,G_{abcd}(t/2)
=\sum_{m=0}^7 N_m(abcd)\,t^m(1-t)^{7-m},
\qquad t=2\delta\in[0,1].
\]
For all $16$ binary words $abcd\in\{0,1\}^4$, $G_{abcd}\equiv0$. For the $65$
nonbinary words, left--right symmetry $G_{dcba}=G_{abcd}$ reduces all local
inequalities to the $35$ lexicographically minimal representatives
$abcd\leq dcba$ printed in Table~\ref{tab:nand-integer-certificate}. Every
entry is a nonnegative integer (ranging from $0$ to $1272$), certifying
$G_{abcd}(\delta)\geq0$ on $[0,1/2]$ and proving
Theorem~\ref{thm:nand-certificate}.

\begin{longtable}{c|rrrrrrrr}
\caption{Complete scaled degree-seven Bernstein integers $N_m(abcd)$ for
$32\,G_{abcd}(t/2)=\sum_{m=0}^7 N_m(abcd)\,t^m(1-t)^{7-m}$ across all $35$
symmetric nonbinary classes.}
\label{tab:nand-integer-certificate}\\
\toprule
$abcd$&$N_0$&$N_1$&$N_2$&$N_3$&$N_4$&$N_5$&$N_6$&$N_7$\\
\midrule
\endfirsthead
\toprule
$abcd$&$N_0$&$N_1$&$N_2$&$N_3$&$N_4$&$N_5$&$N_6$&$N_7$\\
\midrule
\endhead
$000u$&$0$&$0$&$8$&$56$&$156$&$201$&$115$&$24$\\
$001u$&$0$&$16$&$64$&$132$&$148$&$85$&$19$&$0$\\
$00u0$&$32$&$176$&$408$&$524$&$422$&$221$&$74$&$12$\\
$00u1$&$0$&$0$&$8$&$44$&$64$&$41$&$10$&$0$\\
$00uu$&$0$&$0$&$0$&$12$&$22$&$16$&$5$&$0$\\
$010u$&$0$&$16$&$80$&$200$&$268$&$197$&$75$&$12$\\
$011u$&$0$&$0$&$68$&$328$&$556$&$441$&$167$&$24$\\
$01u0$&$0$&$32$&$160$&$316$&$370$&$277$&$122$&$24$\\
$01u1$&$0$&$16$&$56$&$192$&$348$&$313$&$138$&$24$\\
$01uu$&$0$&$16$&$40$&$108$&$218$&$228$&$117$&$24$\\
$0u01$&$32$&$192$&$520$&$884$&$984$&$689$&$274$&$48$\\
$0u0u$&$32$&$176$&$424$&$644$&$668$&$462$&$189$&$36$\\
$0u11$&$0$&$48$&$260$&$656$&$876$&$657$&$270$&$48$\\
$0u1u$&$0$&$16$&$56$&$168$&$272$&$242$&$117$&$24$\\
$0uu0$&$0$&$0$&$16$&$88$&$240$&$316$&$196$&$48$\\
$0uu1$&$0$&$0$&$24$&$192$&$432$&$444$&$228$&$48$\\
$0uuu$&$0$&$0$&$8$&$124$&$322$&$367$&$207$&$48$\\
$100u$&$0$&$0$&$0$&$56$&$182$&$215$&$115$&$24$\\
$101u$&$0$&$0$&$64$&$180$&$198$&$99$&$19$&$0$\\
$10u1$&$0$&$0$&$128$&$440$&$650$&$509$&$210$&$36$\\
$10uu$&$0$&$0$&$112$&$412$&$630$&$498$&$205$&$36$\\
$110u$&$0$&$0$&$80$&$248$&$318$&$211$&$75$&$12$\\
$111u$&$0$&$0$&$140$&$456$&$630$&$455$&$167$&$24$\\
$11u1$&$0$&$0$&$180$&$600$&$878$&$693$&$286$&$48$\\
$11uu$&$0$&$0$&$164$&$552$&$794$&$622$&$265$&$48$\\
$1u0u$&$0$&$0$&$80$&$264$&$384$&$296$&$125$&$24$\\
$1u1u$&$0$&$0$&$96$&$256$&$348$&$292$&$133$&$24$\\
$1uu1$&$0$&$0$&$128$&$440$&$672$&$572$&$260$&$48$\\
$1uuu$&$0$&$0$&$128$&$416$&$608$&$509$&$239$&$48$\\
$u00u$&$0$&$0$&$16$&$144$&$376$&$430$&$230$&$48$\\
$u01u$&$0$&$32$&$208$&$476$&$528$&$310$&$94$&$12$\\
$u0uu$&$0$&$0$&$80$&$260$&$372$&$285$&$120$&$24$\\
$u11u$&$0$&$64$&$392$&$976$&$1272$&$910$&$334$&$48$\\
$u1uu$&$0$&$0$&$96$&$232$&$272$&$221$&$112$&$24$\\
$uuuu$&$0$&$0$&$128$&$400$&$548$&$446$&$218$&$48$\\
\bottomrule
\end{longtable}
% === END appendices/B_nand_certificate.tex ===
% === BEGIN appendices/C_rank_minimality.tex ===
\section{Proofs of Rank, Degree, and Scaling Sharpness}
\label{app:rank-minimality}

This appendix proves all four parts of Proposition~\ref{prop:rank-obstruction}
directly from cyclic word evaluations and explicit coboundaries, without
invoking any converse to coboundary telescoping and without any normalization
or symmetry assumption on the candidate potential. Recall that for any nonempty
cyclic word $y$ and any repetition $y^m$ ($m\geq1$), every counting form
satisfies $w[y^m]=mw[y]$, so $w_1\cycgeq w_2$ implies $w_1[y]\geq w_2[y]$ for
every nonempty cyclic word $y$. Throughout, write
$R_\delta(w):=w-\mathcal C_\delta w$.

\subsection{Rank one: exact threshold \texorpdfstring{$\delta_1^\star=(3-\sqrt{5})/4$}{delta\_1* = (3 - sqrt(5))/4}}

Every $u$-only rank-one form is $w=\alpha\{u\}$ for some $\alpha\in\mathbb R$.

\paragraph{Necessity.}
Suppose $w\cycgeq\mathcal C_\delta w$ and $w\cycgeq C(\delta)\{u\}$ for some
$C(\delta)>0$. Evaluating $w\cycgeq C(\delta)\{u\}$ on $uu$ gives
$2\alpha\geq 2C(\delta)$, hence $\alpha>0$. Evaluating $R_\delta(w)\geq0$ on
the cyclic word $1u$ (length two) using \eqref{eq:nand-local-kernel} gives
\begin{align*}
R_\delta(w)[1u]
&=\alpha\bigl(1-q_\delta(1,u;u)-q_\delta(u,1;u)\bigr)\\
&=\alpha\bigl(1-2(1-\delta)(1-2\delta)\bigr)\\
&=\alpha(-1+6\delta-4\delta^2)\geq0.
\end{align*}
Since $\alpha>0$, one must have $4\delta^2-6\delta+1\leq0$. On $(0,1/2)$, this
holds if and only if
\[
\delta\geq\frac{3-\sqrt{5}}{4}\approx0.190983.
\]

\paragraph{Sufficiency.}
Conversely, let $\delta\in\bigl[\frac{3-\sqrt{5}}{4},\frac12\bigr)$ and take
$w=\{u\}$ (so $w\cycgeq\{u\}$ with $C(\delta)=1$). Its rank-two drift residual
is $r_{ab}=\one_{\{a=u\}}-q_\delta(a,b;u)$. Define the rank-one coboundary
\[
h(0)=0,
\qquad
h(1)=0,
\qquad
h(u)=-(1-\delta)(1-2\delta).
\]
Substituting \eqref{eq:nand-local-kernel} into $\gamma(ab)=r_{ab}+h(a)-h(b)$
for all nine pairs $ab\in\Y^2$ gives:
\begin{align*}
\gamma(00)=\gamma(01)=\gamma(10)=\gamma(11)&=0,\\
\gamma(0u)=(1-2\delta)^2&\geq0,\\
\gamma(1u)&=0,\\
\gamma(u0)=\gamma(uu)=2\delta&\geq0,\\
\gamma(u1)=-1+6\delta-4\delta^2&\geq0.
\end{align*}
Summing $\gamma(y_iy_{i+1})$ around any cyclic word cancels $h(y_i)-h(y_{i+1})$
and yields $w\cycgeq\mathcal C_\delta w$. This proves Part~(1).

\subsection{Rank two: direct four-word obstruction on \texorpdfstring{$(0,1/9]$}{(0, 1/9]}}

Let $w=\sum_{v\in\Y^2}\alpha_v\{v\}$ be an arbitrary $u$-only rank-two form
(with $\alpha_{00}=\alpha_{01}=\alpha_{10}=\alpha_{11}=0$ and arbitrary
$\alpha_{0u},\alpha_{u0},\alpha_{1u},\alpha_{u1},\alpha_{uu}\in\mathbb R$, not
assumed symmetric). Suppose $w\cycgeq\mathcal C_\delta w$ and
$w\cycgeq C(\delta)\{u\}$ for some $C(\delta)>0$. Evaluating domination on the
length-three cyclic word $uuu$ gives
\begin{equation}
3\alpha_{uu}=w[uuu]\geq C(\delta)\{u\}[uuu]=3C(\delta)
\implies \alpha_{uu}\geq C(\delta)>0.
\label{eq:r2-dom-uuu}
\end{equation}

Now evaluate $R_\delta(w)[y]$ directly on the four cyclic words $01u1$,
$101uu$, $01uu$, and $10uu$ (all of length at least four). Because $01u1$ and
$101uu$ are cyclically invariant under reversal ($1u10$ and $uu101$ are cyclic
shifts), while $01uu$ and $10uu$ are reversals of each other, symmetry of
$q_\delta(a,b;c)=q_\delta(b,a;c)$ implies that $R_\delta(w)[01u1]$,
$R_\delta(w)[101uu]$, and $R_\delta(w)[01uu]+R_\delta(w)[10uu]$ depend on
$\alpha$ only through the three combinations
\[
x=\frac{\alpha_{0u}+\alpha_{u0}}{2},
\qquad
y=\frac{\alpha_{1u}+\alpha_{u1}}{2},
\qquad
z=\alpha_{uu}.
\]
Direct expansion from \eqref{eq:nand-local-kernel} gives:
\begin{align}
R_\delta(w)[01u1]
&=(-4\delta+16\delta^2-20\delta^3+8\delta^4)x \notag\\
&\quad+(4\delta+2\delta^2-4\delta^3)y \notag\\
&\quad+(-1+6\delta-13\delta^2+12\delta^3-4\delta^4)z,
\label{eq:r2-word-1}\\
R_\delta(w)[101uu]
&=(-4\delta+12\delta^2-8\delta^3)x
 +(12\delta^2-8\delta^3)y \notag\\
&\quad+(-1+10\delta-16\delta^2+8\delta^3)z,
\label{eq:r2-word-2}\\
\frac{R_\delta(w)[01uu]+R_\delta(w)[10uu]}{2}
&=(1-2\delta+4\delta^2)x
 +(-1+2\delta+4\delta^2)y \notag\\
&\quad+(4\delta-4\delta^2)z.
\label{eq:r2-word-3}
\end{align}

Define the four integer polynomials
\begin{align}
p_1(\delta)&=2-16\delta+24\delta^2-16\delta^3,\label{eq:r2-p1}\\
p_2(\delta)&=9\delta-14\delta^2+24\delta^4-16\delta^5,\label{eq:r2-p2}\\
p_3(\delta)&=8\delta-44\delta^2+108\delta^3-152\delta^4+112\delta^5-32\delta^6,\label{eq:r2-p3}\\
D(\delta)&=2-19\delta+10\delta^2+100\delta^3-272\delta^4 \notag\\
&\quad+336\delta^5-224\delta^6+64\delta^7.\label{eq:r2-D}
\end{align}
Expanding \eqref{eq:r2-word-1}--\eqref{eq:r2-D} directly shows that the
coefficients of $x$ and $y$ vanish identically as polynomials in $\delta$,
leaving the exact polynomial identity
\begin{equation}
\begin{aligned}
&p_1(\delta)R_\delta(w)[01u1]
 +p_2(\delta)R_\delta(w)[101uu]\\
&\quad+\frac{p_3(\delta)}{2}\bigl(R_\delta(w)[01uu]+R_\delta(w)[10uu]\bigr)
=-D(\delta)\,\alpha_{uu}.
\end{aligned}
\label{eq:r2-master-identity}
\end{equation}

To certify the signs of $p_1,p_2,p_3,D$ on $[0,1/9]$, put $s=9\delta\in[0,1]$
and expand each polynomial in the Bernstein basis $B_j^d(s)$ on $[0,1]$. The
exact Bernstein coefficient lists are:
\begin{itemize}
\item $p_1$: $\bigl(2,\ \frac{38}{27},\ \frac{74}{81},\ \frac{362}{729}\bigr)$,
\item $p_2$: $\bigl(0,\ \frac{1}{5},\ \frac{31}{81},\ \frac{74}{135},\ \frac{7622}{10935},\ \frac{49043}{59049}\bigr)$,
\item $p_3$: $\bigl(0,\ \frac{4}{27},\ \frac{316}{1215},\ \frac{139}{405},\ \frac{7940}{19683},\ \frac{78878}{177147},\ \frac{251104}{531441}\bigr)$,
\item $D$: $\bigl(2,\ \frac{107}{63},\ \frac{2386}{1701},\ \frac{5699}{5103},\ \frac{193678}{229635},\ \frac{241555}{413343},\ \frac{181138}{531441},\ \frac{542125}{4782969}\bigr)$.
\end{itemize}
Every Bernstein coefficient of $p_1,p_2,p_3$ is nonnegative, and every
Bernstein coefficient of $D$ is strictly positive. Hence on $[0,1/9]$ one has
$p_1(\delta),p_2(\delta),p_3(\delta)\geq0$ and $D(\delta)>0$. Since
$R_\delta(w)[y]\geq0$ for each of the four words, the left-hand side of
\eqref{eq:r2-master-identity} is nonnegative, while \eqref{eq:r2-dom-uuu}
makes the right-hand side at most $-D(\delta)C(\delta)<0$, a contradiction.
(At $\delta=1/10$, dividing \eqref{eq:r2-master-identity} by
$D(1/10)=21558/78125$ recovers the rational weights
$p_1/D=8125/3593$, $p_2/D=9925/3593$, and $p_3/(2D)=2955/3593$.)

\subsection{Rank two: explicit feasibility at \texorpdfstring{$\delta=1/8$}{delta = 1/8}}

Set $\delta=1/8$ and consider the symmetric $u$-only rank-two potential $w$
with nonzero coefficients
\[
\alpha_{0u}=\alpha_{u0}=\frac{2}{3},
\qquad
\alpha_{1u}=\alpha_{u1}=\frac{6}{5},
\qquad
\alpha_{uu}=1.
\]
Its rank-three drift residual $r^{\mathrm{drift}}_{abc}=\alpha_{ab}-\sum_{xy\in\Y^2}\alpha_{xy}q_{1/8}(a,b;x)q_{1/8}(b,c;y)$
and domination residual $r^{\mathrm{dom}}_{abc}=\alpha_{ab}-\one_{\{a=u\}}$
are certified cyclically nonnegative by the rank-two coboundaries
$h^{\mathrm{drift}},h^{\mathrm{dom}}:\Y^2\to\mathbb Q$ whose only nonzero
entries are
\begin{align*}
h^{\mathrm{drift}}(0u)&=-\frac{143}{1280},&
h^{\mathrm{drift}}(1u)&=-\frac{959}{1280},&
h^{\mathrm{drift}}(u0)&=-\frac{519}{1280},\\
h^{\mathrm{drift}}(u1)&=-\frac{573}{1280},&
h^{\mathrm{drift}}(uu)&=-\frac{319}{640},
\end{align*}
and $h^{\mathrm{dom}}(ab)=-1/3$ for $a\in\{0,1\}$ (zero for $a=u$).
Direct substitution over all $27$ words $abc\in\Y^3$ verifies
$r^\star_{abc}+h^\star(ab)-h^\star(bc)\geq0$ for both $\star\in\{\mathrm{drift},\mathrm{dom}\}$,
so telescoping around any cyclic word proves $w\cycgeq\mathcal C_{1/8}w$ and
$w\cycgeq\{u\}$. This completes Part~(2).

\subsection{Rank three: impossibility of noise-independent potentials}

Suppose a fixed ($\delta$-independent) rank-three $u$-only form $w$ satisfies
$w\cycgeq\mathcal C_\delta w$ for all $\delta\in(0,\epsilon)$ and
$w\cycgeq C\{u\}$ for some $C>0$ (with no symmetry or nonnegativity assumption
on $w$). Because each entry of $C_3(\delta)$ is a polynomial in $\delta$,
passing to the limit $\delta\downarrow0$ gives $w\cycgeq\mathcal C_0 w$, and
evaluating $w\cycgeq C\{u\}$ on $u$ (equivalently $uuu$) gives $w[u]\geq C>0$.

Define the positive integer cyclic-word combination
\begin{equation}
\begin{aligned}
q_{\mathrm{sym}}
&:=[001u]+[00u1]+2[0uu111]+2[0111uu]\\
&\quad+[0u1u]+[11u1u]+3[01uu1]+5[11uu1].
\end{aligned}
\label{eq:deg0-qsym}
\end{equation}
Direct expansion of $\mathcal C_\delta$ from \eqref{eq:nand-local-kernel} and
\eqref{eq:C3-entry} across all nineteen rank-three $u$-only basis words
verifies two exact identities valid for every rank-three $u$-only form $w$:
\begin{align}
R_0(w)[00uuu]+R_0(w)[11uu1]&=0,
\label{eq:deg0-breather}\\
\left.\frac{\mathrm d}{\mathrm d\delta}R_\delta(w)[11uu1]\right|_{\delta=0}
+R_0(w)[q_{\mathrm{sym}}]
&=-2\,w[u].
\label{eq:deg0-first-order}
\end{align}
Identity \eqref{eq:deg0-breather} reflects the noiseless period-two orbit
$00uuu\mapsto 11uu1\mapsto 00uuu$.

Now for any $\delta\in(0,\epsilon)$, nonnegativity of $R_0(w)$ on $00uuu$ and
on every word in $q_{\mathrm{sym}}$, together with nonnegativity of
$R_\delta(w)$ on $11uu1$, gives
\begin{align*}
0&\leq\frac{1}{\delta}\bigl(R_0(w)[00uuu]+R_\delta(w)[11uu1]\bigr)
  +R_0(w)[q_{\mathrm{sym}}]\\
 &=\frac{1}{\delta}\bigl(R_0(w)[00uuu]+R_0(w)[11uu1]\bigr)\\
 &\quad+\left.\frac{\mathrm d}{\mathrm d\delta}R_\delta(w)[11uu1]\right|_{\delta=0}
  +R_0(w)[q_{\mathrm{sym}}]+O(\delta)\\
 &=-2\,w[u]+O(\delta)
 \leq -2C+O(\delta),
\end{align*}
where the $O(\delta)$ remainder depends only on the fixed form $w$. Taking
$\delta\downarrow0$ yields a contradiction, proving Part~(3).

\subsection{Rank three: exact \texorpdfstring{$O(\delta^2)$}{O(delta\string^2)} coercive-drift barrier}

Define the two nonnegative integer cyclic-word combinations
\begin{align}
\alpha&:=[u]+[00uuu]+[11uu1],
\label{eq:mu-alpha}\\
\beta&:=2[0u1u]+2[11u1u]+2[0uu111]+2[0111uu] \notag\\
&\quad+4[01uu1]+4[11uu1],
\label{eq:mu-beta}
\end{align}
and set $\mu_\delta:=\alpha+\delta\beta$. Notice that $\{u\}[\alpha]=1+3+2=6$
and $\{u\}[\beta]=4+4+4+4+8+8=32$. Direct polynomial expansion of
\eqref{eq:C3-entry} across all nineteen rank-three $u$-only basis words
verifies identically for every rank-three $u$-only form $w$:
\begin{align}
R_0(w)[\alpha]&=0,
\label{eq:mu-d0}\\
\left.\frac{\mathrm d}{\mathrm d\delta}R_\delta(w)[\alpha]\right|_{\delta=0}
+R_0(w)[\beta]&=0.
\label{eq:mu-d1}
\end{align}
Equation \eqref{eq:mu-d0} holds because $u\mapsto u$ is fixed and
$00uuu\leftrightarrow 11uu1$ is a period-two orbit at $\delta=0$.

Because every entry of $C_3(\delta)$ is a degree-six polynomial in $\delta$,
\eqref{eq:mu-d0}--\eqref{eq:mu-d1} imply that $R_\delta(w)[\mu_\delta]$ is
divisible by $\delta^2$ as a polynomial in $\delta$ for every rank-three
$u$-only form $w=\sum_{v\in\Y^3}\alpha_v\{v\}$:
\[
R_\delta(w)[\mu_\delta]
=\delta^2\sum_{v:\,u\in v}\alpha_v\,P_v(\delta)
\]
for explicit fixed degree-five integer polynomials $P_v(\delta)$. Setting
\[
K:=\sup_{\delta\in[0,1/2]}\sum_{v:\,u\in v}|P_v(\delta)|<\infty,
\]
any uniformly bounded family $w_\delta$ with
$\sup_\delta\max_v|\alpha_v(\delta)|\leq M<\infty$ and
$R_\delta(w_\delta)\cycgeq c(\delta)\{u\}$ satisfies
\[
(6+32\delta)c(\delta)
=c(\delta)\{u\}[\mu_\delta]
\leq R_\delta(w_\delta)[\mu_\delta]
\leq KM\delta^2
\]
for all $\delta\in(0,1/2)$. Hence $c(\delta)\leq\frac{KM}{6}\delta^2$, proving
Part~(4).
% === END appendices/C_rank_minimality.tex ===

\ifdefined\twocolumnedition
\else
\clearpage
\fi
\section*{Acknowledgment}
The authors acknowledge the use of AI assistants during the preparation of this
work: OpenAI Codex was used to assist with numerical exploration,
linear-programming searches, and exact verification scripts for the candidate
potentials and coboundaries, and Google Gemini was used to assist with
manuscript drafting and exposition. All mathematical statements, proofs, and
exact certificates were reviewed and verified by the authors, who take full
responsibility for the content of the paper.

\bibliographystyle{IEEEtran}
\bibliography{references}

\begin{thebibliography}{10}
\providecommand{\url}[1]{#1}
\csname url@samestyle\endcsname
\providecommand{\newblock}{\relax}
\providecommand{\bibinfo}[2]{#2}
\providecommand{\BIBentrySTDinterwordspacing}{\spaceskip=0pt\relax}
\providecommand{\BIBentryALTinterwordstretchfactor}{4}
\providecommand{\BIBentryALTinterwordspacing}{\spaceskip=\fontdimen2\font plus
\BIBentryALTinterwordstretchfactor\fontdimen3\font minus
  \fontdimen4\font\relax}
\providecommand{\BIBforeignlanguage}[2]{{%
\expandafter\ifx\csname l@#1\endcsname\relax
\typeout{** WARNING: IEEEtran.bst: No hyphenation pattern has been}%
\typeout{** loaded for the language `#1'. Using the pattern for}%
\typeout{** the default language instead.}%
\else
\language=\csname l@#1\endcsname
\fi
#2}}
\providecommand{\BIBdecl}{\relax}
\BIBdecl

\bibitem{vonNeumann1956}
J.~von Neumann, ``Probabilistic logics and the synthesis of reliable organisms
  from unreliable components,'' in \emph{Automata Studies}, ser. Annals of
  Mathematics Studies, C.~E. Shannon and J.~McCarthy, Eds.\hskip 1em plus 0.5em
  minus 0.4em\relax Princeton, NJ, USA: Princeton University Press, 1956,
  vol.~34, pp. 43--98.

\bibitem{EvansSchulman1999}
W.~S. Evans and L.~J. Schulman, ``Signal propagation and noisy circuits,''
  \emph{IEEE Transactions on Information Theory}, vol.~45, no.~7, pp.
  2367--2373, Nov. 1999.

\bibitem{MakurMosselPolyanskiy2020}
A.~Makur, E.~Mossel, and Y.~Polyanskiy, ``Broadcasting on random directed
  acyclic graphs,'' \emph{IEEE Transactions on Information Theory}, vol.~66,
  no.~2, pp. 780--812, Feb. 2020.

\bibitem{MakurMosselPolyanskiy2022}
------, ``Broadcasting on two-dimensional regular grids,'' \emph{IEEE
  Transactions on Information Theory}, vol.~68, no.~10, pp. 6297--6334, Oct.
  2022.

\bibitem{BreslerGuoPolyanskiy2023}
\BIBentryALTinterwordspacing
G.~Bresler, C.~Guo, and Y.~Polyanskiy, ``Linear programs with polynomial
  coefficients and applications to {1D} cellular automata,'' 2023,
  arXiv:2204.06357, version 3. [Online]. Available:
  \url{https://arxiv.org/abs/2204.06357}
\BIBentrySTDinterwordspacing

\bibitem{HolroydMarcoviciMartin2019}
A.~E. Holroyd, I.~Marcovici, and J.~B. Martin, ``Percolation games,
  probabilistic cellular automata, and the hard-core model,'' \emph{Probability
  Theory and Related Fields}, vol. 174, no. 3--4, pp. 1187--1217, Aug. 2019.

\bibitem{Gacs2001}
P.~G{\'a}cs, ``Reliable cellular automata with self-organization,''
  \emph{Journal of Statistical Physics}, vol. 103, no. 1--2, pp. 45--267, Apr.
  2001.

\bibitem{Gray2001}
L.~F. Gray, ``A reader's guide to {G}{\'a}cs's ``positive rates'' paper,''
  \emph{Journal of Statistical Physics}, vol. 103, no. 1--2, pp. 1--44, Apr.
  2001.

\bibitem{BubleyDyer1997}
R.~Bubley and M.~Dyer, ``Path coupling: A technique for proving rapid mixing in
  markov chains,'' in \emph{Proceedings of the 38th Annual Symposium on
  Foundations of Computer Science}.\hskip 1em plus 0.5em minus 0.4em\relax
  Miami Beach, FL, USA: IEEE Computer Society, 1997, pp. 223--231.

\bibitem{LevinPeresWilmer2009}
D.~A. Levin, Y.~Peres, and E.~L. Wilmer, \emph{Markov Chains and Mixing
  Times}.\hskip 1em plus 0.5em minus 0.4em\relax Providence, RI, USA: American
  Mathematical Society, 2009.

\bibitem{Unger2008}
F.~Unger, ``Noise threshold for universality of two-input gates,'' \emph{IEEE
  Transactions on Information Theory}, vol.~54, no.~8, pp. 3693--3698, Aug.
  2008.

\end{thebibliography}

\end{document}